\documentclass[journal=jacsat,manuscript=article]{achemso}

\usepackage[T1]{fontenc}
\usepackage{lmodern}
\usepackage{microtype}

\usepackage{amsmath}
\usepackage{amssymb}
\usepackage{amsthm}

\usepackage[version=4]{mhchem}

\usepackage{graphicx}
\usepackage{float}

\usepackage{braket}

\SectionNumbersOn
\setkeys{acs}{maxauthors=0}

\usepackage{xcolor}
\definecolor{revisionred}{RGB}{180,20,20}

\newif\ifshowrevisions
\showrevisionsfalse

\ifshowrevisions
  
\else
  
\fi

\usepackage{hyperref}
\hypersetup{breaklinks=true,colorlinks=true,allcolors=blue}

\title{Nonadiabatic Rovibrational Transitions in \ce{Na2} Driven by Tunable One-Color and Two-Color Laser Fields}

\author{Feng An}
\email{anfeng@westlake.edu.cn}
\affiliation{Department of Chemistry, School of Science and Research Center for Industries of the Future, Westlake University, Hangzhou, Zhejiang 310030, China}
\alsoaffiliation{Institute of Natural Sciences, Westlake Institute for Advanced Study, Hangzhou, Zhejiang 310024, China}

\author{Jiayue Han}
\affiliation{Department of Chemistry, School of Science and Research Center for Industries of the Future, Westlake University, Hangzhou, Zhejiang 310030, China}

\author{Wenjie Dou}
\email{douwenjie@westlake.edu.cn}
\affiliation{Department of Chemistry, School of Science and Research Center for Industries of the Future, Westlake University, Hangzhou, Zhejiang 310030, China}
\alsoaffiliation{Institute of Natural Sciences, Westlake Institute for Advanced Study, Hangzhou, Zhejiang 310024, China}
\alsoaffiliation{Key Laboratory for Quantum Materials of Zhejiang Province, Department of Physics, School of Science and Research Center for Industries of the Future, Westlake University, Hangzhou, Zhejiang 310030, China}

\begin{document}

\begin{abstract}

We present a systematic time-dependent Schrödinger equation study of light-induced nonadiabatic dynamics in the rovibrational transitions of \ce{Na2}, focusing on how the dynamics responds to external laser-field parameters. For single-mode fields, we investigate the dependence of rovibrational population transfer on laser-field parameters under continuous-wave and Gaussian-pulse fields, and find that enhanced population transfer is associated with near-resonant coupling and proximity to light-induced conical intersections within the scanned ranges. Increasing the intensity redistributes the rovibrational populations and can broaden their distributions, while the total population transfer depends on both photon energy and intensity in continuous-wave fields. For single-mode Gaussian pulses at a photon energy of 1.968~eV, shorter pulses produce broader vibrational population distributions, whereas increasing the pulse duration promotes rotational excitation.
For double-mode continuous-wave fields, a weak second mode largely preserves the dominant vibrational population channel induced by the first mode alone, whereas a stronger second mode can qualitatively modify the dominant transfer channel. Additional vibrational population peaks are observed and tentatively attributed to two-photon-like and three-step transitions involving both $X\,{}^1\Sigma_g^+$ and $A\,{}^1\Sigma_u^+$ electronic states of \ce{Na2} in the present calculations. 
\end{abstract}

\noindent\textbf{TOC Graphic}

\begin{center}
\includegraphics[width=0.6\linewidth]{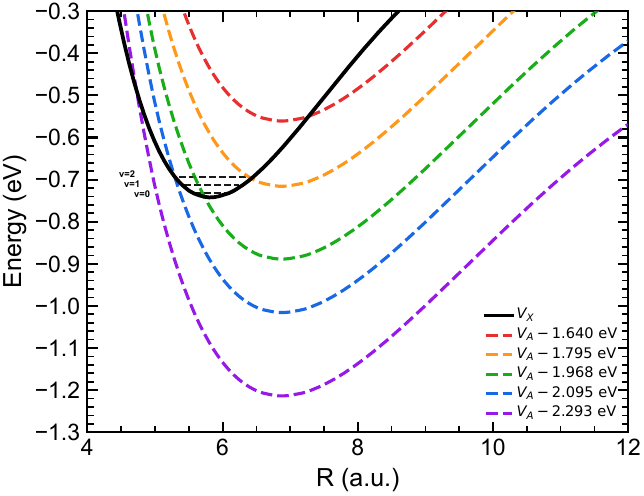}
\end{center}

\newpage

Nonadiabatic effects between electronic and nuclear motions play  a fundamental role in molecular dynamics and chemical processes.\cite{doi:https://doi.org/10.1002/9780470142813.ch2,1991Nonadiabatic,annurev:/content/journals/10.1146/annurev.physchem.55.091602.094335,2012Nonadiabatic,doi:10.1021/acs.accounts.6b00295} Such effects can significantly influence rovibrational population transfer by the nonadiabatic coupling. It is among the various manifestations of nonadiabaticity that conical intersections (CIs), which are degeneracies where two or more potential energy surfaces intersect, represent a significant form, enabling non-radiative transitions in chemical energy conversion processes.\cite{annurev-physchem-032210-103522,doi:10.1073/pnas.0407997101,2010Conical,10.1021/acs.accounts.8b00571,2020Intermolecular,10.1021/acs.jpclett.0c01278}

Light-induced conical intersections (LICIs) have emerged as a significant concept, analogous to natural CIs in molecular reaction processes, for understanding light-matter interaction.~\cite{Moiseyev_2008} It was demonstrated that exposing molecules to laser fields can artificially create intersections even in CI-free systems, such as diatomic molecular systems. Unlike natural CIs, whose characteristics are determined by intrinsic molecular properties, LICIs offer external tunability. The internuclear locations of LICIs and the strength of the associated nonadiabatic couplings can be tuned by varying the photon energy, field intensity, and polarization of the laser fields.~\cite{PhysRevLett.116.143004,PhysRevLett.122.063603,Kubel2020probing3,doi:10.1021/acs.jpclett.0c01574,D0SC05164K,10.1021/acs.jpclett.4c02312} These findings also open new avenues for manipulating nonadiabatic dynamics in strong-field molecular dissociation.~\cite{PhysRevLett.85.4876,PhysRevA.68.053401,PhysRevA.77.033416,PhysRevA.84.033422,PhysRevA.88.043413} In this context, diatomic molecules provide the simplest molecular systems for investigating LICI formation, and \ce{Na2} in particular has been established as a prototypical system for studying LICI-mediated nonadiabatic dynamics.~\cite{Moiseyev_2008,Halasz2011conical,Moiseyev2011the,Sindelka2011strong,Halasz2011light,Halasz2012light,Halasz2012the,Szidarovszky2018direct,PhysRevA.100.033414} Specifically, LICI-driven rovibrational dynamics have been investigated by Vibók and co-workers.~\cite{Szidarovszky2018direct,PhysRevA.100.033414} They found that the overall peak intensities increase when the quasienergy of the initial field-dressed state approaches the LICI energy and when the dressing-field strength increases. Varying the photon energy and field intensity can modify the properties of LICIs and thereby alter the rovibrational dynamics. Within the single-mode Floquet model, the photon energy determines the location of the LICI, whereas the field intensity controls the coupling strength in its vicinity. Moreover, in their double-mode calculations, the weak second probe field was treated perturbatively rather than including both fields nonperturbatively in the dynamical propagation. They found that when the weak probe pulse is sufficiently long to average out interference contributions to the transition probability, the light-dressed spectrum can be expressed as a weighted sum of individual spectral contributions. In addition, recent studies have treated bichromatic laser fields nonperturbatively to investigate multiple LICIs and their roles in controlling nonadiabatic dynamics.~\cite{Kubel2020probing3,Sun2023directly,Sun2024manipulating,Barriga2024floquet} By introducing additional laser-dressed channels, bichromatic driving can create multiple LICIs and thereby offer new routes for controlling nonadiabatic dynamics. While our previous work~\cite{10.1021/acs.jpclett.6c02764} focused on how the parameters of the second laser field modify LICIs and the associated nonadiabatic dynamics in the \ce{Na2} system, the present study examines the state-resolved consequences of laser-field control. In particular, we investigate how photon energy, field intensity, and pulse duration influence  rovibrational population transfer, and how bichromatic driving modifies the dominant vibrational transfer channels and gives rise to additional population features. 
Accordingly, this work addresses three main scientific questions. First, how do photon energy and field intensity influence rovibrational population transfer, and how are these effects related to near-resonant coupling and LICIs? Second, how does bichromatic driving modify the rovibrational population distributions relative to monochromatic driving, particularly in the weak and strong second field regimes? Third, how do the characteristic rovibrational population distributions differ between continuous-wave and finite-duration pulsed fields?

To address these questions, the time-dependent Schrödinger equation (TDSE),~\cite{PhysRevA.45.4998,Cederbaum1997,Tannor2007Introduction,Weinacht2019FieldFree} which provides a general framework for simulating nonadiabatic dynamics, is used to investigate how the light-induced nonadiabatic rovibrational dynamics of \ce{Na2} responds to systematic variations in the parameters of one-color and two-color laser fields. The first question is addressed by systematically varying the photon energy and intensity of a single-mode field to examine their respective effects on rovibrational population transfer. The second question is addressed by introducing a second mode and systematically varying its photon energy and intensity relative to those of the first mode, with both fields treated nonperturbatively in the TDSE calculations. The third question is addressed by comparing the rovibrational population distributions obtained under continuous-wave and Gaussian-pulse field for both single-mode and double-mode configurations, with different pulse durations considered. In both single-mode and double-mode configurations, the laser fields are linearly polarized along the laboratory-fixed \(z\) axis. The peak electric-field amplitude \(E_i\) of each mode is related to the corresponding field intensity \(I_i\) by \(I_i=\epsilon_0 c E_i^2/2\), where \(\epsilon_0\) is the vacuum permittivity and \(c\) is the speed of light. With the center-of-mass motion separated, the nuclear rotation is characterized by the rotational quantum number \(j\) and its projection quantum number \(M\) onto the laboratory-fixed \(z\) axis. For the linearly polarized fields considered here, \(M\) is conserved. Following previous studies~\cite{Halasz2012the,Szidarovszky2018direct}, the dynamics are restricted to the \(M=0\) subspace in all calculations. The nuclear dynamics are thus described by the internuclear distance \(R\) and the molecular orientation angle \(\theta\) relative to the polarization axis.

\begin{figure}[H]
\centering
\includegraphics[width=1.00\linewidth]{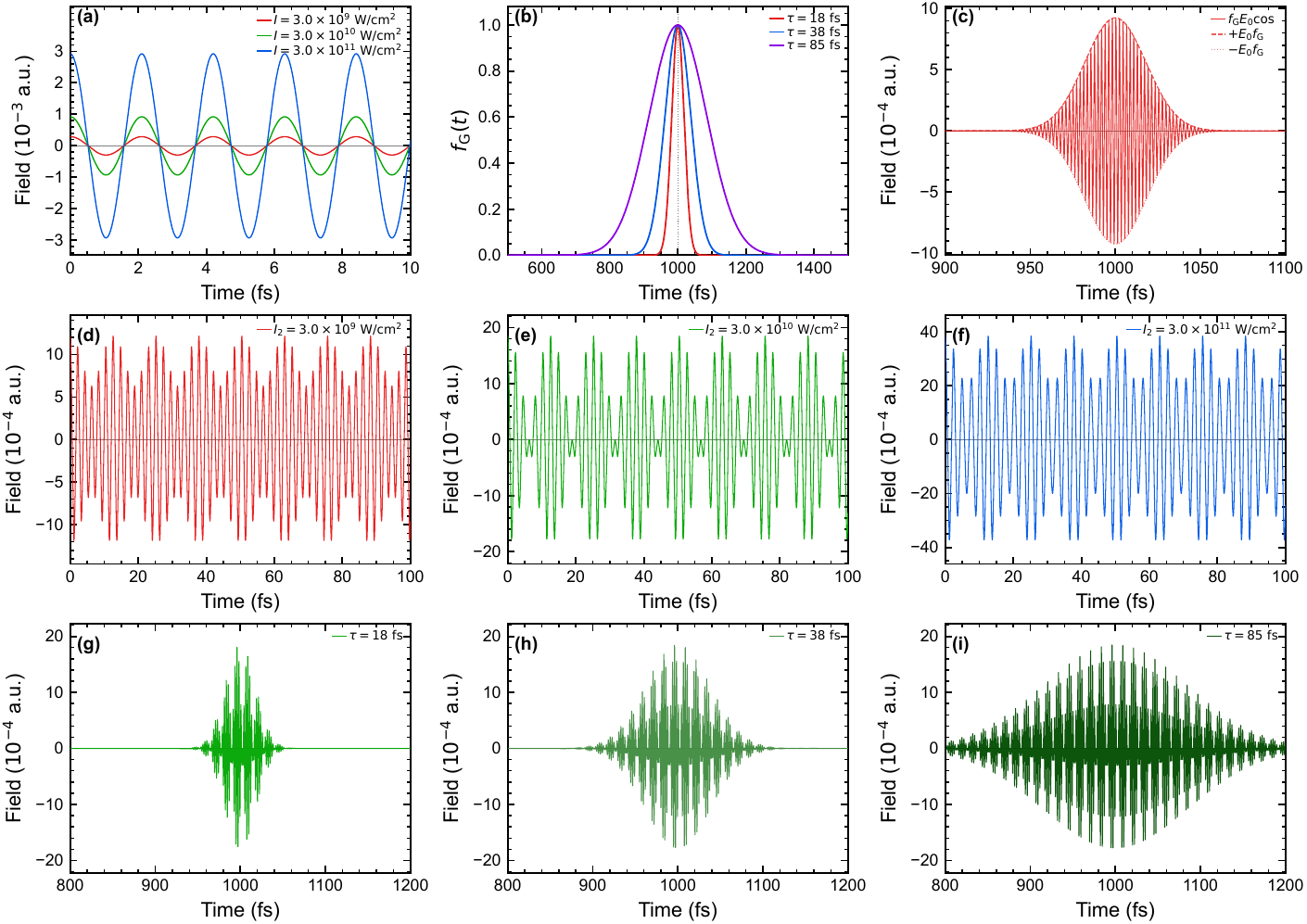}
\caption{External laser fields used in the dynamics calculations. (a)~Single-mode continuous-wave field \(E_0\cos(\omega_c t)\) at different intensities, with \(\hbar\omega_c=1.968~\mathrm{eV}\). (b)~Gaussian envelope \(f_G(t)\) centered at \(t_0=1~\mathrm{ps}\), with \(\tau=18\), \(38\), and \(85~\mathrm{fs}\). (c)~Single-mode Gaussian-pulse field \(f_G(t)E_0\cos(\omega_c t)\) with \(\tau=18~\mathrm{fs}\), \(I_0=3.0\times10^{10}~\mathrm{W/cm^2}\), and \(\hbar\omega_c=1.968~\mathrm{eV}\). (d)--(f)~Double-mode continuous-wave field \(E_1\cos(\omega_1 t)+E_2\cos(\omega_2 t)\) with \(I_1=3.0\times10^{10}~\mathrm{W/cm^2}\), \(\hbar\omega_1=1.968~\mathrm{eV}\), and \(\hbar\omega_2=1.640~\mathrm{eV}\), for \(I_2=3.0\times10^{9}\), \(3.0\times10^{10}\), and \(3.0\times10^{11}~\mathrm{W/cm^2}\), respectively. (g)--(i)~Double-mode Gaussian-pulse field \(f_G(t)[E_1\cos(\omega_1 t)+E_2\cos(\omega_2 t)]\) centered at \(t_0=1~\mathrm{ps}\), with \(I_1=I_2=3.0\times10^{10}~\mathrm{W/cm^2}\), \(\hbar\omega_1=1.968~\mathrm{eV}\), and \(\hbar\omega_2=1.640~\mathrm{eV}\), for \(\tau=18\), \(38\), and \(85~\mathrm{fs}\), respectively.}
\label{fig:laser-fields}
\end{figure}

The $X\,{}^1\Sigma_g^+$ and $A\,{}^1\Sigma_u^+$ electronic states are hereafter referred to simply as the $X$ and $A$ states, respectively. The field-free potential energy curves $V_X(R)$ and $V_A(R)$, together with the transition dipole moment $d(R)$ between the two electronic states, are used in the dynamical calculations.~\cite{Zemke1981investigation,Magnier1993potential}  We employ the rovibronic basis $\{|X,v,j\rangle,|A,v,j\rangle\}$, where each basis state is characterized by its electronic state, vibrational quantum number $v$, and rotational quantum number $j$. The time-dependent Hamiltonian of the coupled two-state \ce{Na2} system interacting with the laser field can be expressed as a function of $(R,\theta,t)$ in atomic units ($\hbar=1$) as follows~\cite{Halasz2012light,Halasz2012the}: 

\begin{equation}
\label{eq:time-dependent-hamiltonian}
\hat{H}(R,\theta,t)=
-\frac{1}{2\mu}\frac{\partial^2}{{\partial}R^2}\mathbb{I}_2
+\frac{\hat{L}^2}{2\mu{R^2}}\mathbb{I}_2 +\begin{pmatrix}V_{X}(R) & V_{12}(R,\theta,t) \\ V_{12}(R,\theta,t) & V_{A}(R)\end{pmatrix},
\end{equation}
where $\mu$ is the reduced mass of \ce{Na2}, $R$ is the internuclear distance, and $\hat{L}$ is the nuclear rotational angular momentum operator. The Hamiltonian in Eq.~\eqref{eq:time-dependent-hamiltonian} can be decomposed into
the nuclear kinetic energy operator $\hat{T}(R,\theta)$
and the potential energy operator
$\hat{V}(R,\theta,t)$. $V_{12}(R,\theta,t)$ is the light-induced coupling arising from the interaction between the transition dipole moment and the laser field. The form of \(V_ {12}(R,\theta,t)\) depends on the field configuration. For a single-mode field, the coupling is given by

\begin{equation}
V_{12}(R,\theta,t)=-{{d}}(R)\cos(\theta)f(t)E_0\cos(\omega_ct),
\end{equation}
where $d(R)$ is the electronic transition dipole moment and $E_0$ is the maximum amplitude determined by the intensity $I_0$ of the laser field. $\omega_c$ denotes the carrier angular frequency of the laser field, and the corresponding photon energy is $\hbar\omega_c$ ($\hbar=1$ in atomic units). The transition dipole moment is defined as $\bra{X}\hat{d}(R)\ket{A}$. $f(t)$ denotes the amplitude envelope of the laser field. For the continuous-wave case, the system is initially prepared in a field-free rovibrational eigenstate, and the laser field is switched on at $t=0$ and maintained throughout the propagation. Moreover, we use Gaussian envelopes~\cite{10.1021/jp504889e} $f_{\mathrm{G}}(t)=\exp\!\left[-\frac{(t-t_0)^2}{2\tau^2}\right]$ to describe pulsed fields. The Gaussian envelopes are centered at \(t_0=1~\mathrm{ps}\), with temporal widths of \(\tau=18\), \(38\) and \(85~\mathrm{fs}\), where $\tau$ denotes the standard deviation of the amplitude envelope, as shown in Figure~\ref{fig:laser-fields}(b) in the dynamics calculations. 

For two modes with parallel polarizations and a common temporal envelope, the coupling is

\begin{equation}
V_{12}(R,\theta,t)=-{d}(R)\cos(\theta)f(t)[E_1\cos(\omega_1t)+E_2\cos(\omega_2t)],
\end{equation}
where the quantities are defined as aforementioned.

\begin{figure}[H]
\centering
\includegraphics[width=1.00\linewidth]{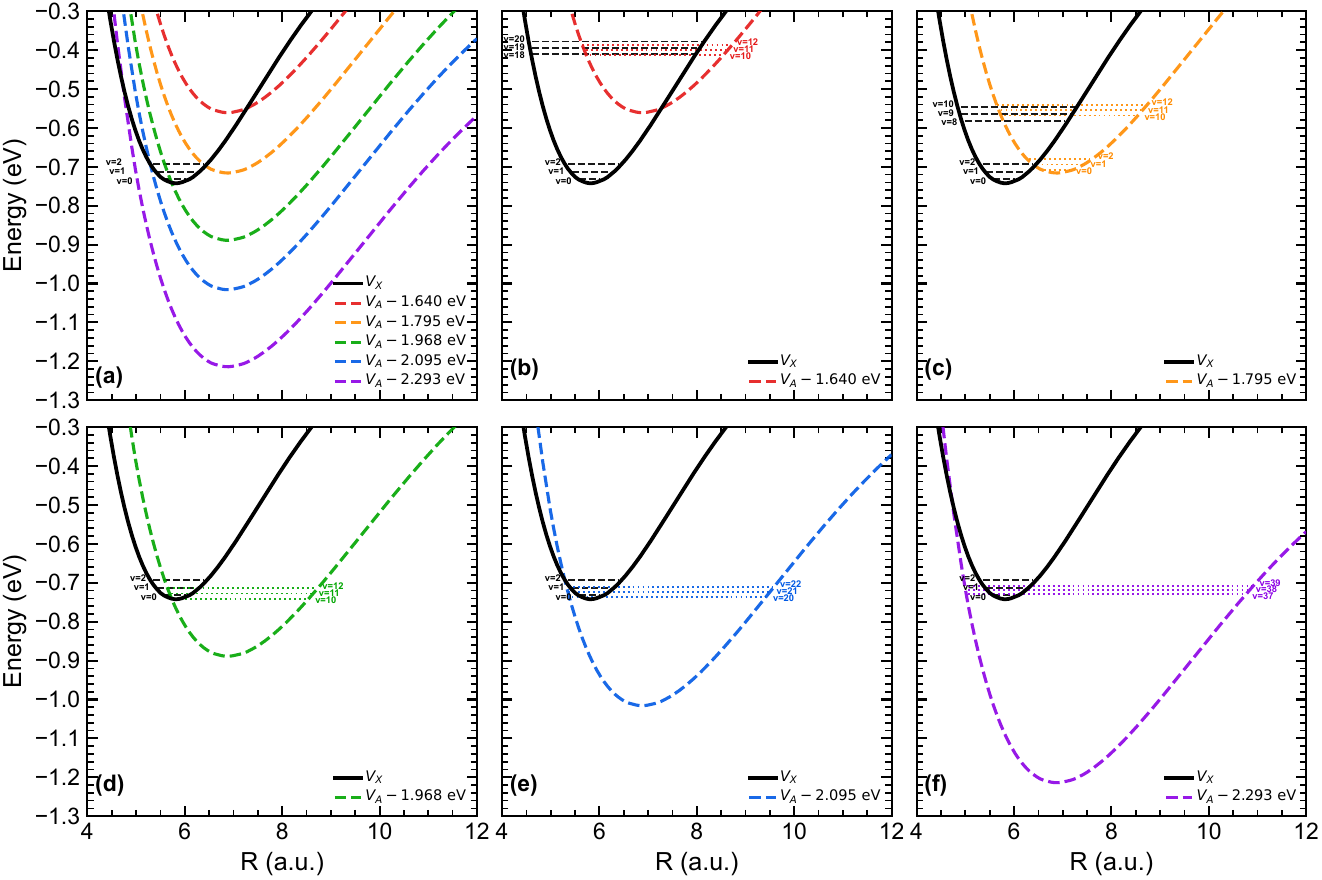}
\caption{The diabatic Floquet potential energy curves of \ce{Na2} in the laser field with $\theta=\pi/2$. The field-free potential $V_X(R)$ is shown together with the light-dressed potentials $V_A(R)-\hbar\omega_c$, with $\hbar\omega_c$ ranging over 1.640, 1.795, 1.968, 2.095, and 2.293~eV. The field-dressed vibrational energy levels of the ground state and the field-dressed excited states are represented by dashed lines inside the corresponding potential curves.}
\label{fig:floquet-potentials}
\end{figure}

Within the single-photon Floquet approximation for a single-mode continuous-wave field, the diabatic Floquet potential matrix is given by
\begin{equation}
\hat{V}^{\mathrm{F}}(R,\theta)=
\begin{pmatrix}V_{X}(R) & W(R,\theta) \\ W(R,\theta) & V_{A}(R)-\omega_c\end{pmatrix},
\end{equation}
where $W(R,\theta)=-d(R)\cos(\theta)E_0/2$ is the field-induced coupling for a constant envelope $f(t)=1$. The field-dressed electronic potential energies $\varepsilon_i(R,\theta)$ and the corresponding electronic eigenstates $|\phi_i(R,\theta)\rangle$ are obtained by solving the eigenvalue equation at fixed nuclear coordinates $(R,\theta)$,
\begin{equation}
\hat{V}^{\mathrm{F}}(R,\theta)
|\phi_i(R,\theta)\rangle
=
\varepsilon_i(R,\theta)
|\phi_i(R,\theta)\rangle.
\label{eq:floquet_dia}
\end{equation}
The potential energy curves shown in Figure~\ref{fig:floquet-potentials} correspond to \(\theta=\pi/2\), at which $W(R,\theta)$ vanishes. The vibrational energy levels are obtained separately by diagonalizing the radial nuclear Hamiltonians associated with \(V_X(R)\) and \(V_A(R)-\omega_c\) (\(\hbar=1\)) for \(j=0\). The actual wave-packet propagation is performed by using the explicitly time-dependent Hamiltonian in Eq.~\eqref{eq:time-dependent-hamiltonian}.

In the TDSE framework,~\cite{PhysRevA.45.4998,Cederbaum1997} the time evolution is governed by

\begin{equation}
i\frac{\partial}{{\partial}t}\Psi(R,\theta,t)=\hat{H}(R,\theta,t)\Psi(R,\theta,t).
\end{equation}
The evolution of the wavefunction is propagated over a sufficiently small time step,

\begin{equation}
\Psi(R,\theta,t+\Delta{t})\approx e^{-{{i}}\hat{H}(R,\theta,t)\Delta{t}}\Psi(R,\theta,t).
\end{equation}
Within each time step, the Hamiltonian is approximated as piecewise constant, and the frozen-time propagator is evaluated by
using a symmetric second-order decomposition,~\cite{Trotter1959,Suzuki1993,Poulin2011} 
\begin{equation}
e^{-{{i}}\hat{H}(R,\theta,t)\Delta{t}}\approx e^{-{{i}}\hat{T}(R,\theta)\Delta{t}/2}e^{-{{i}}\hat{V}(R,\theta,t)\Delta{t}}e^{-{{i}}\hat{T}(R,\theta)\Delta{t}/2}.
\end{equation}
The wave-packet propagation is performed using the
split-operator method~\cite{Kosloff1983a,Kosloff1988time} and the nuclear coordinates $(R,\theta)$ are represented
using discrete variable representations
(DVRs).~\cite{Lill1982discrete,Light1985generalized,Colbert1992a,Light2000discrete}

The time-evolved wavefunction is expanded in the
field-free rovibronic basis $|\alpha,v,j\rangle$ as~\cite{Halasz2012the,Szidarovszky2018direct,PhysRevA.100.033414} 
\begin{equation}
\label{eq:expansion}
\Psi(t)=\sum_{\alpha,v,j} c_{\alpha vj}(t) |\alpha,v,j\rangle,
\end{equation}
where $\alpha=X,A$ denotes the electronic state, and $v$ and $j$ are the vibrational and rotational quantum numbers, respectively. The expansion coefficients are obtained by projection
\begin{equation}
\label{eq:cvJ}
c_{\alpha vj}(t)
=\langle \alpha,v,j | \Psi(t)\rangle,
\end{equation}
where the population of each rovibrational channel is defined as
\begin{equation}
\label{eq:PvJ}
P_{\alpha vj}(t)
=
\left|c_{\alpha vj}(t)\right|^2
,
\end{equation}
and the marginal vibrational and rotational distributions are obtained by
summing over the complementary quantum number,
\begin{equation}
\label{eq:Pvib}
P_{\alpha, v}^{\mathrm{vib}}(t)=\sum_j P_{\alpha vj}(t),
\qquad
P_{\alpha, j}^{\mathrm{rot}}(t)=\sum_v P_{\alpha vj}(t).
\end{equation}

The radial coordinate is represented by a 150-point sinc DVR over $R\in[1,12]$ bohr, while the angular coordinate is represented by a 55-point Gauss--Legendre DVR over $\theta\in[0,\pi]$. The propagation time step is 1 a.u. Numerical convergence and grid-sensitivity tests under representative continuous-wave field conditions are presented in the Supporting Information (SI). The population distributions are insensitive to spatial-grid refinement and a reduction in the propagation time step under the reference conditions. At higher field intensities, the calculated populations retain some quantitative sensitivity to the angular-grid resolution. Accordingly, the high-intensity results are interpreted primarily in terms of qualitative changes in the rovibrational population distributions. 

The persistent long-time population oscillations make comparisons at individual times sensitive to the instantaneous oscillation phase in continuous-wave fields. To reduce the sensitivity of the reported populations to the instantaneous oscillation phase in continuous-wave fields, we characterize the long-time population distributions by averaging over the interval $[t_1,t_2]=[10,15]$~ps. For each rovibronic channel, we define the normalized time-averaged channel population associated with $|\alpha,v,j\rangle$ ($\alpha=X,A$) as
\begin{equation}
\overline{P}_{\alpha vj}=\frac{\displaystyle\int_{t_1}^{t_2}P_{\alpha vj}(t)dt}{\sum_{\alpha,v,j}\displaystyle\int_{t_1}^{t_2}{P_{\alpha vj}(t)}dt}.
\label{eq:time_averaged_channel_fraction}
\end{equation}
For continuous-wave fields, the reported populations represent time-averaged projections onto the field-free rovibronic basis in the presence of the driving field. In contrast, for Gaussian-pulse fields, the populations are evaluated at $t=1500$~fs, when the
laser field has essentially vanished. Therefore, the comparison concerns the characteristic population distributions under the two protocols. The wavefunctions are initially prepared separately
in the field-free rovibrational states $|X,0,0\rangle$, $|X,0,1\rangle$, $|X,1,0\rangle$, and $|X,1,1\rangle$, respectively. For single-mode continuous-wave field, three laser intensities, $I_0=3.0\times10^{9}$, $3.0\times10^{10}$, and $3.0\times10^{11}~
\mathrm{W/cm^2}$, are considered, together with five photon energies, $\hbar\omega_c=1.640$, $1.795$, $1.968$, $2.095$, and $2.293$~eV.
For single-mode Gaussian-pulse field, the intensity is fixed at $I_0=3.0\times10^{10}~\mathrm{W/cm^2}$, while the same photon energies
are considered for different pulse durations.
For double-mode continuous-wave field, the photon energy of the first mode is fixed at $\hbar\omega_1=1.968$~eV, for which the LICI is
located near $R\approx5.8$~bohr at $\theta=\pi/2$. The corresponding photon energies and intensities of the two modes are summarized in Table~\ref{tab:laser_parameters}. For double-mode Gaussian-pulse field, the same intensities of $I_1=I_2=3.0\times10^{10}~\mathrm{W/cm^2}$ are used, with $\hbar\omega_1=1.968$~eV and $\hbar\omega_2=1.640$, $1.795$, $2.095$, and $2.293$~eV for different pulse durations. The single-mode and double-mode continuous-wave and Gaussian-pulse configurations are illustrated in Figure~\ref{fig:laser-fields}.

\begin{figure}[H]
\centering
\includegraphics[width=1.0\linewidth]{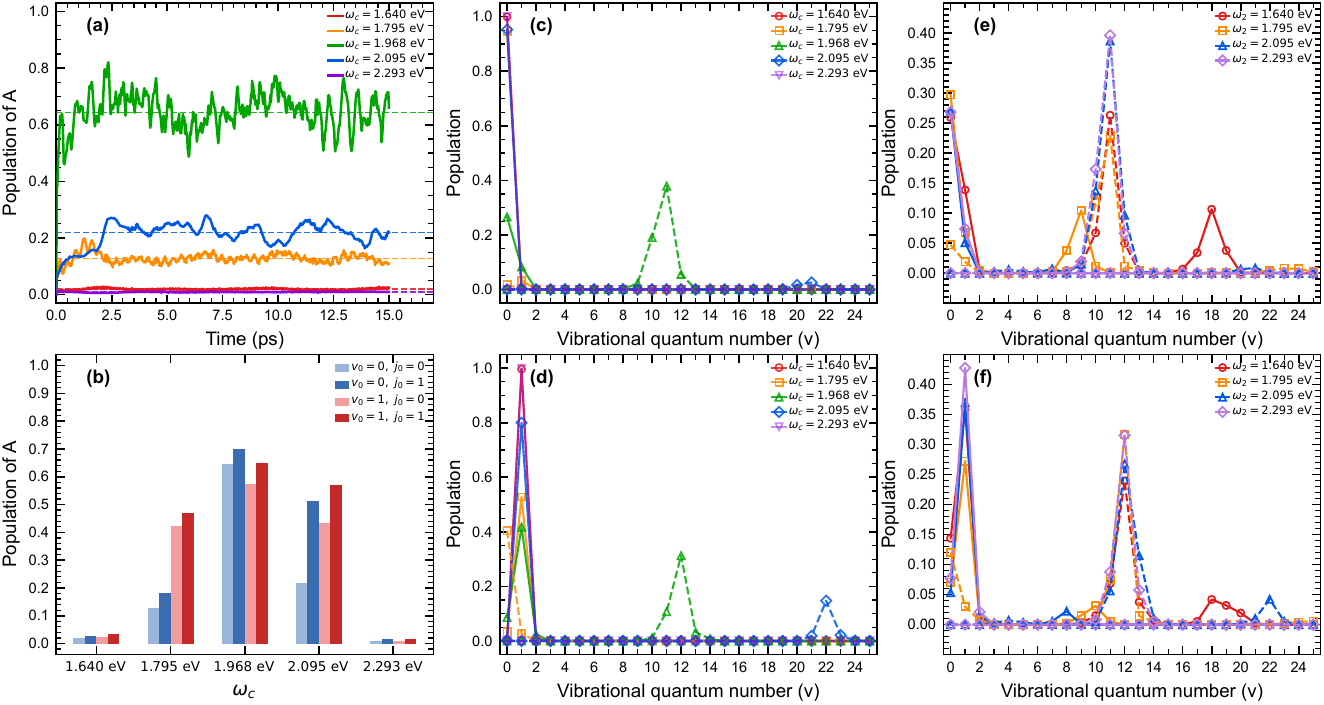}
\caption{The populations from the dynamics calculations. (a) \(A\)-state population for different laser photon energies at $I_0=3.0\times10^{10}~\mathrm{W/cm^2}$ versus propagation time; the initial state is $(v_0,j_0)=(0,0)$, and the dashed lines indicate the time-integrated fractions over $10$--$15~\mathrm{ps}$. (b) Time-averaged \(A\)-state populations for different laser photon energies at $I_0=3.0\times10^{10}~\mathrm{W/cm^2}$ for initial rovibrational states. (c),(d) Populations under single-mode Gaussian pulses ($\tau=85~\mathrm{fs}$) at different photon energies and $I_0=3.0\times10^{10}~\mathrm{W/cm^2}$ for initial states $(v_0,j_0)=(0,0)$ and $(1,0)$, respectively. The markers on the solid lines denote the vibrational states of the \(X\) state, while those on the dashed lines denote the vibrational states of the \(A\) state. (e),(f) Populations under double-mode Gaussian pulses ($\tau=85~\mathrm{fs}$) with $\hbar\omega_1=1.968~\mathrm{eV}$ and $\hbar\omega_2\neq1.968~\mathrm{eV}$ at $I_1=I_2=3.0\times10^{10}~\mathrm{W/cm^2}$ for initial states $(v_0,j_0)=(0,0)$ and $(1,0)$, respectively. The markers on the solid lines denote the vibrational states of the \(X\) state, while those on the dashed lines denote the vibrational states of the \(A\) state.}
\label{fig:photon-energy-populations}
\end{figure}

The LICI energy can be tuned by the laser photon energy as shown in Figure~\ref{fig:floquet-potentials}. Figure~\ref{fig:floquet-potentials} also illustrates the near-resonant relationships between the vibrational states associated with the ground electronic state and the field-dressed excited electronic states. Combined with the dynamics results in Figure~\ref{fig:photon-energy-populations}, they indicate that enhanced population transfer is associated with near-resonant coupling and the proximity of the corresponding vibrational energy levels to the LICI region. Within the parameter ranges considered, the largest population transfer is observed at $\hbar\omega_c=1.968$~eV in Figure~\ref{fig:photon-energy-populations}(a), where the near-resonantly coupled vibrational states are located close to the LICI energy. In contrast, at $\hbar\omega_c=2.293$ eV, the near-resonantly coupled vibrational states lie farther in energy from the LICI, and substantially weaker population transfer is observed.

As shown in Figure~\ref{fig:photon-energy-populations}(b), the time-averaged \(A\)-state population at $\hbar\omega_c=1.795$~eV is substantially enhanced when the initial vibrational quantum number changes from \(v_0=0\) to \(v_0=1\). The corresponding vibrationally resolved populations under 85 fs Gaussian pulses are presented in Figures~\ref{fig:photon-energy-populations}(c) and \ref{fig:photon-energy-populations}(d), respectively. A comparison of these two panels reveals a pronounced dependence of the population transfer on the initial vibrational quantum number (\(v_0=0\) and \(v_0=1\)). For $\hbar\omega_c=1.640$~eV at $I_0=3.0\times10^{10}~\mathrm{W/cm^2}$, no appreciable near-resonant coupling is found between the $X$-state and the field-dressed $A$-state, resulting in negligible population transfer. More interestingly, for \(\hbar\omega_c=1.795\)~eV, no effective near-resonant coupling is established for $v_0=0$ under the continuous-wave field with $I_0=3.0\times10^{10}~\mathrm{W/cm^2}$, and the population transfer is therefore strongly suppressed despite the proximity to the LICI region. In contrast, when $v_0=1$, near-resonantly coupled states become accessible, leading to appreciable population transfer to vibrational levels of the excited electronic state. Figure~\ref{fig:photon-energy-populations}(a) also illustrates the usefulness of the time-integrated fraction analysis in treating the persistent oscillatory dynamics in a continuous-wave field. These results demonstrate that proximity to the LICI alone does not guarantee efficient population transfer. Effective near-resonant coupling is also required, highlighting the combined role of energetic resonance and LICI proximity in the rovibrational dynamics.

Figures~\ref{fig:photon-energy-populations}(e) and \ref{fig:photon-energy-populations}(f) reveal additional vibrational population peaks in the $X$ electronic state under bichromatic excitation. Specifically, a peak appears near $v=9$ for $\hbar\omega_1=1.968$~eV and $\hbar\omega_2=1.795$~eV, whereas another peak appears near $v=18$ for $\hbar\omega_1=1.968$~eV and $\hbar\omega_2=1.640$~eV. As summarized in Table~\ref{tab:energy_matching}, the corresponding vibrational energy differences are 0.169 and 0.323~eV which approximately match the photon energy differences 0.173~eV and 0.328~eV, respectively. This close energy correspondence is consistent with the two-photon-like transition involving the combination of the two laser frequencies. These additional vibrational peaks suggest that bichromatic driving can open population-transfer channels beyond the dominant near-resonant single-mode excitation channels. 

\begin{figure}[H]
\centering
\includegraphics[width=1.0\linewidth]{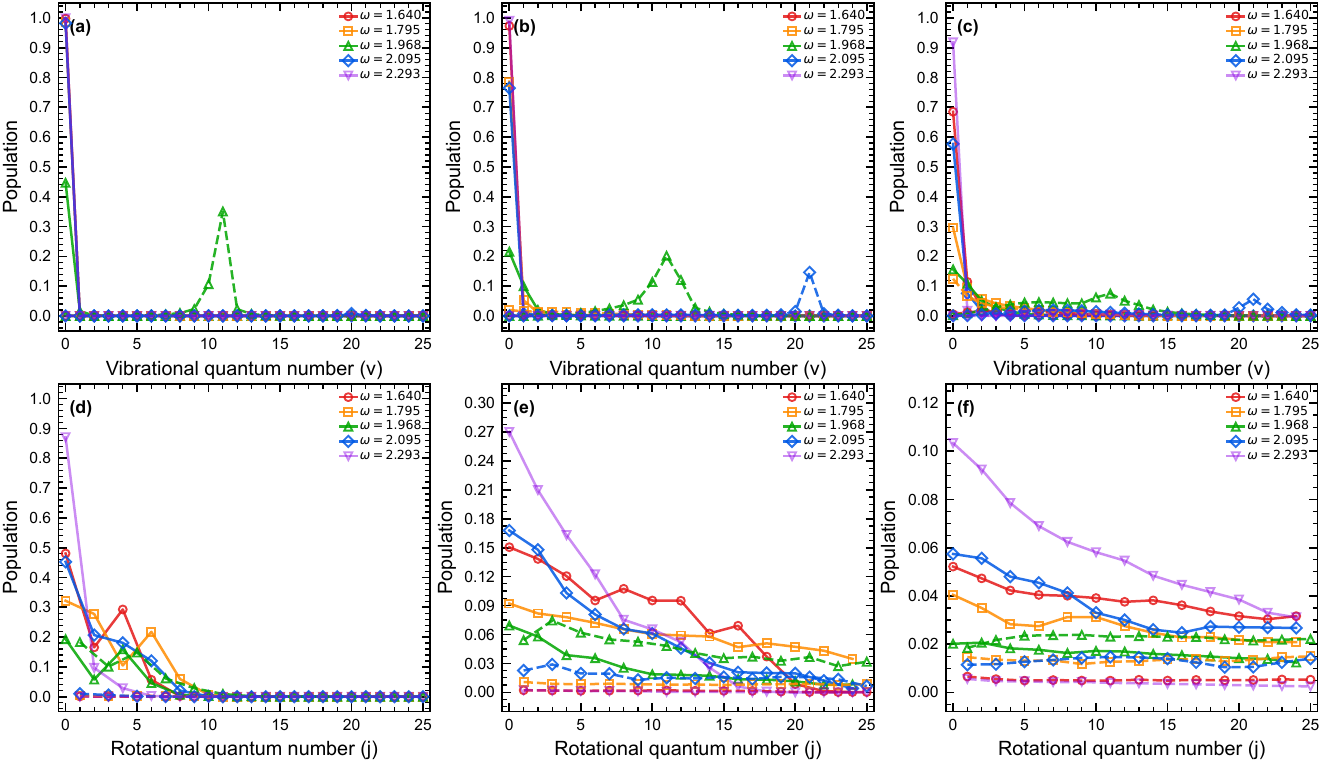}
\caption{The populations from the dynamics calculations in the single-mode continuous-wave field for the initial rovibrational state $(v_0,j_0)=(0,0)$. (a)--(c) Vibrational populations for different laser photon energies at $I_0=3.0\times10^{9}~\mathrm{W/cm^2}$ (a), $3.0\times10^{10}~\mathrm{W/cm^2}$ (b), and $3.0\times10^{11}~\mathrm{W/cm^2}$ (c). (d)--(f) Rotational populations under the same conditions as (a)--(c), respectively. All results are time-integrated fractions over $10$--$15~\mathrm{ps}$. Markers on solid and dashed lines denote the vibrational [(a)--(c)] or rotational [(d)--(f)] states of the \(X\) and \(A\) states, respectively. }
\label{fig:one-color-cw}
\end{figure}

Figures~\ref{fig:one-color-cw}(a)--(c) show time-integrated vibrational population fractions over 10--15~ps for the single-mode continuous-wave field with initial state \((v_0,j_0)=(0,0)\). As the field intensity \(I_0\) increases from \(3.0\times10^{9}\) to \(3.0\times10^{10}\)~\(\mathrm{W/cm^2}\), the changes in the population distributions can be interpreted in terms of the Autler-Townes effect and intensity borrowing, as discussed by Vibók et al.~\cite{Szidarovszky2018direct}.
Upon further increasing the intensity to \(3.0\times10^{11}~\mathrm{W/cm^2}\), a broader vibrational distribution appears at $\hbar\omega_c=1.968$~eV. This broadening is consistent with the combined influence of AC Stark shifts, Autler-Townes splitting, intensity borrowing, and repeated \(X\)-\(A\) transitions. These effects may collectively contribute to the observed population redistribution, without requiring a shift in the LICI position within the single-mode Floquet picture in the present calculations.

For electric-dipole transitions driven by parallel-polarized laser fields between the \(X\) and \(A\) electronic states, the angular dependence of the coupling imposes the rotational selection rule \(\Delta j=\pm1\) in the homonuclear Na\(_2\) molecule,~\cite{VERMA1981131,10.1119/5.0123126} as illustrated in Figures~\ref{fig:one-color-cw}(d)--(f). Within the displayed rotational range (\(0\leq j\leq25\)), increasing the laser intensity promotes population redistribution toward higher rotational states. Similar to the intensity-induced broadening of the vibrational distribution, this rotational excitation can be attributed to the field-induced coupling, repeated \(X\)-\(A\) transitions with energy shifts and intensity-borrowing effects, which collectively contribute to the redistribution of population toward higher rotational states. As shown in Figures~S3 and~S4 of the SI, the principal features of the broadened A-state vibrational distribution at $\hbar\omega_c=1.968$ eV are preserved upon radial- and angular-grid refinement. Appreciable populations of higher rotational states within the displayed range are also retained, although the individual rotational populations exhibit quantitative sensitivity to the angular-grid resolution.

\begin{figure}[H]
\centering
\includegraphics[width=1.0\linewidth]{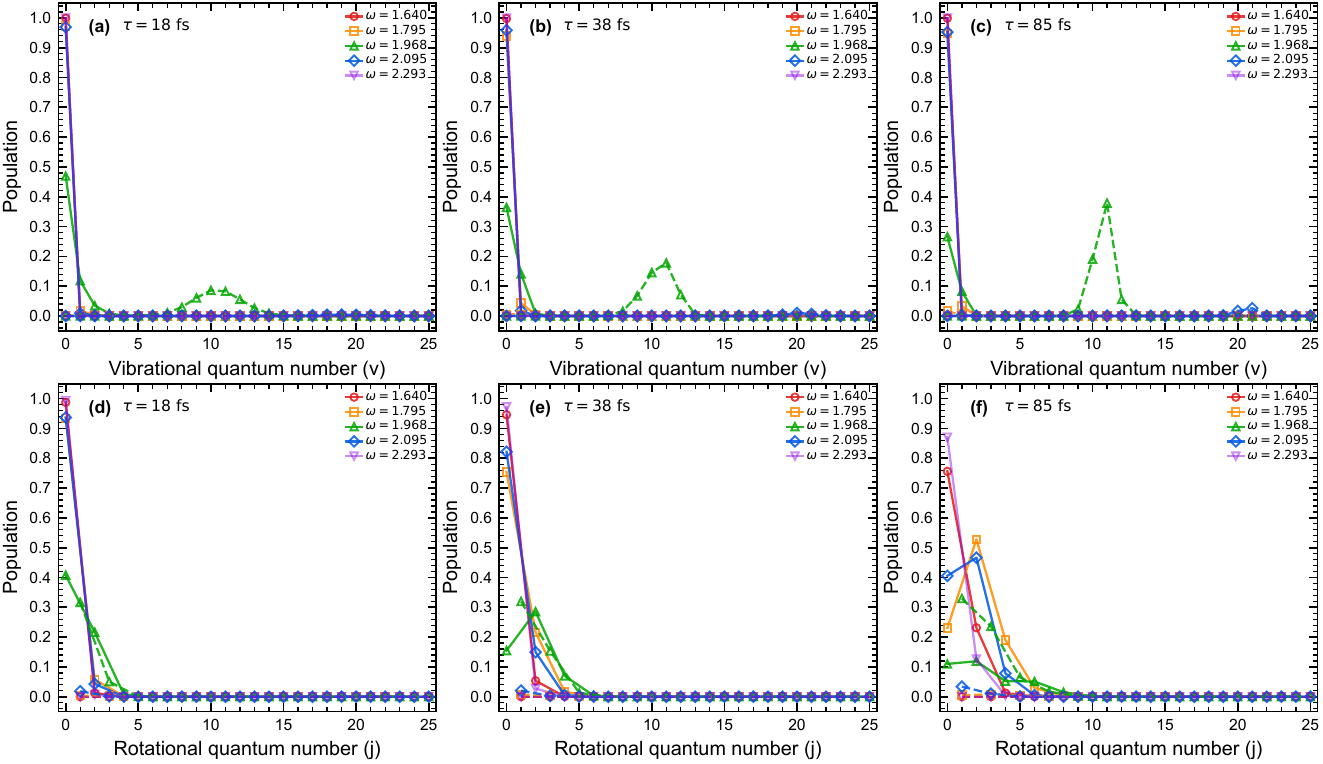}
\caption{The populations from the dynamics calculations in the single-mode Gaussian pulse fields for the initial rovibrational state $(v_0,j_0)=(0,0)$ with $I_0=3.0\times10^{10}~\mathrm{W/cm^2}$ and \(f_G(t)\) centered at \(t_0=1~\mathrm{ps}\) . (a)--(c) Vibrational populations for different laser photon energies at $\tau=18~\mathrm{fs}$ (a), $\tau=38~\mathrm{fs}$ (b), and $\tau=85~\mathrm{fs}$ (c). (d)--(f) Rotational populations under the same conditions as (a)--(c), respectively. Markers on solid and dashed lines denote the vibrational [(a)--(c)] or rotational [(d)--(f)] states of the \(X\) and \(A\) states, respectively.}
\label{fig:one-color-pulses}
\end{figure}

To investigate the effects of the temporal envelope of the single-mode field, we consider Gaussian pulses centered at \(t_0=1~\mathrm{ps}\), with the electric field written as \(f_G(t)E_0\cos(\omega_c t)\), for \(\tau=18\), \(38\), and \(85~\mathrm{fs}\) at \(I_0=3.0\times10^{10}~\mathrm{W/cm^2}\), as shown in Figure~\ref{fig:one-color-pulses}. Figures~\ref{fig:one-color-pulses}(a)--(c) show that the vibrational distributions obtained with Gaussian pulses are qualitatively similar to those obtained in the constant-envelope (continuous-wave) case. However, at a photon energy of 1.968 eV for the shorter pulses (\(\tau=18\) and \(38~\mathrm{fs}\)), the vibrational distribution becomes broader than that for \(\tau=85~\mathrm{fs}\). This broadening is consistent with the wider spectral bandwidth associated with the shorter pulse duration, which allows a broader range of vibrational transitions to be addressed. For short pulses, the \(A\leftarrow X\) population transfer is reduced relative to the long-pulse and continuous-wave cases. This reduction is associated with the shorter effective interaction time, which limits the accumulation of transition amplitude. Figures~\ref{fig:one-color-pulses}(d)--(f) show that the rotational distribution differs appreciably from that under the long-time continuous-wave field. For the shortest pulse \(\tau=18~\mathrm{fs}\), the rotational populations are predominantly confined to the lowest rotational states at most photon energies. More pronounced population redistribution among the low-$j$ states is observed at $\hbar\omega_c=1.968$ eV. As \(\tau\) increases, rotational excitation becomes more pronounced. The rotational population distributions extend toward higher \(j\) values as the pulse duration increases. This behavior indicates that the field-induced rotational excitation accumulates over a longer interaction time, while the broadening toward high \(j\) remains limited under ultrafast conditions.

To investigate the effects of bichromatic field interaction, we use a laser field with the first mode fixed at \(\hbar\omega_1=1.968~\mathrm{eV}\) and \(I_1=3.0\times10^{10}~\mathrm{W/cm^2}\), together with a second mode whose photon energy and intensity are varied. These first-mode parameters are selected because they produce appreciable population transfer with a well-defined dominant vibrational peak near $v=11$, providing the result for examining the effects of the second mode.

\begin{figure}[H]
\centering
\includegraphics[width=1.0\linewidth]{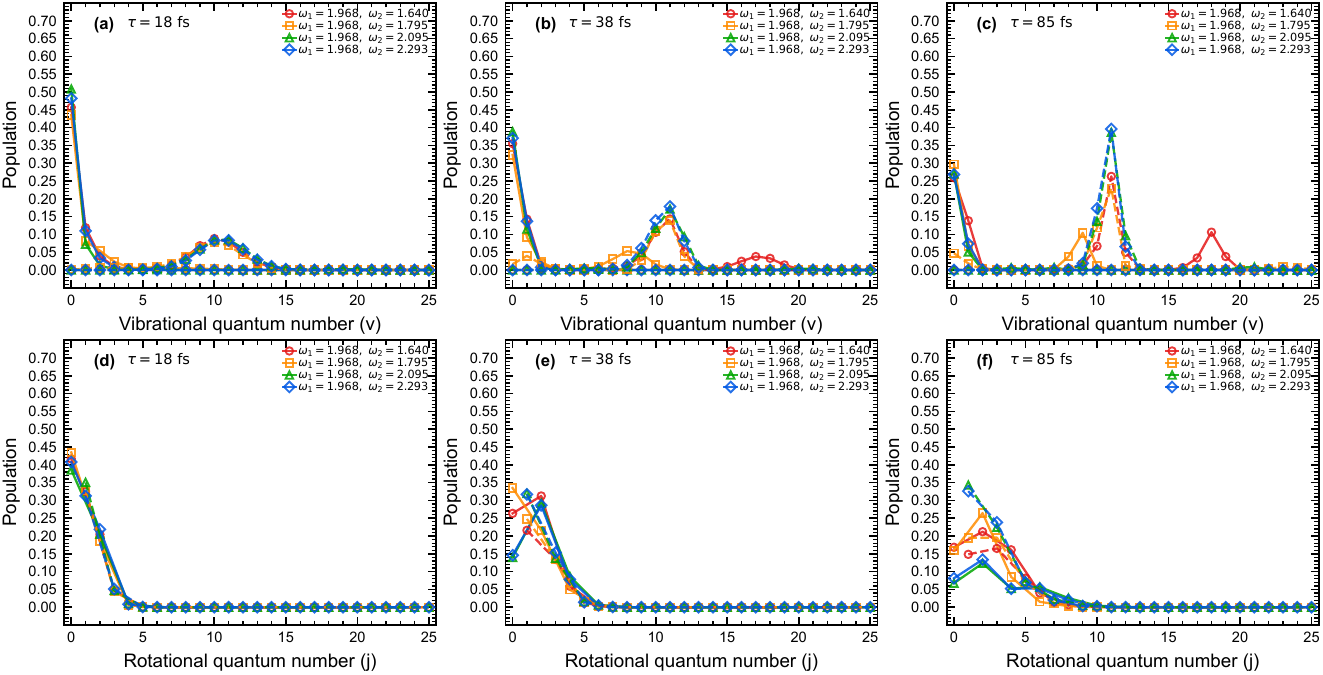}
\caption{The populations from the dynamics calculations in the double-mode Gaussian pulse field for the initial rovibrational state $(v_0,j_0)=(0,0)$. (a)--(c) Vibrational populations and (d)--(f) rotational populations for a fixed first mode ($\hbar\omega_1=1.968~\mathrm{eV}$, $I_1=3.0\times10^{10}~\mathrm{W/cm^2}$) and different second-mode photon energies ($\hbar\omega_2\neq1.968~\mathrm{eV}$) at $I_2=3.0\times10^{10}~\mathrm{W/cm^2}$ with $\tau=18~\mathrm{fs}$ (a),(d); $\tau=38~\mathrm{fs}$ (b),(e); and $\tau=85~\mathrm{fs}$ (c),(f). Markers on solid and dashed lines denote the vibrational [(a)--(c)] or rotational [(d)--(f)] states of the \(X\) and \(A\) states, respectively. }
\label{fig:two-color-pulses}
\end{figure}

Compared with the single-mode Gaussian-pulse results shown in Figure~\ref{fig:one-color-pulses}, Figure~\ref{fig:two-color-pulses} shows that, for the shortest pulse ($\tau=18$~fs), the second laser mode produces no pronounced changes in the overall range or main-peak position of the excited $A$-state vibrational distributions, although the peak heights and total populations may vary with the second-mode photon energy (1.640-2.293~eV), while the first-mode photon energy is fixed at 1.968~eV. For the 85~fs pulse with the initial rovibrational state \((0,0)\), the main peak remains near \(v=11\) but its height varies from about \(0.25\) to \(0.40\) with the second-mode photon energy, and the total \(A\)-state population varies substantially, from approximately 0.40 to 0.70. This indicates that the second mode can significantly affect the overall population transfer without noticeably shifting the dominant vibrational channel associated with the first mode. Thus, the main-peak position and the total population transfer exhibit different sensitivities to the second-mode photon energy. As the pulse duration increases, a clear dependence of the \(X\)-state vibrational distributions on the second-mode photon energy emerges. The pronounced vibrational excitation observed in the \(X\) state is associated with the two-photon-like transitions in the present calculations, as discussed above. Moreover, the rotational excitation becomes more pronounced, following a trend similar to that observed in the single-mode pulse field, in both the \(X\) and \(A\) states shown in Figures~\ref{fig:two-color-pulses}(d)--(f).

\begin{figure}[H]
\centering
\includegraphics[width=1.0\linewidth]{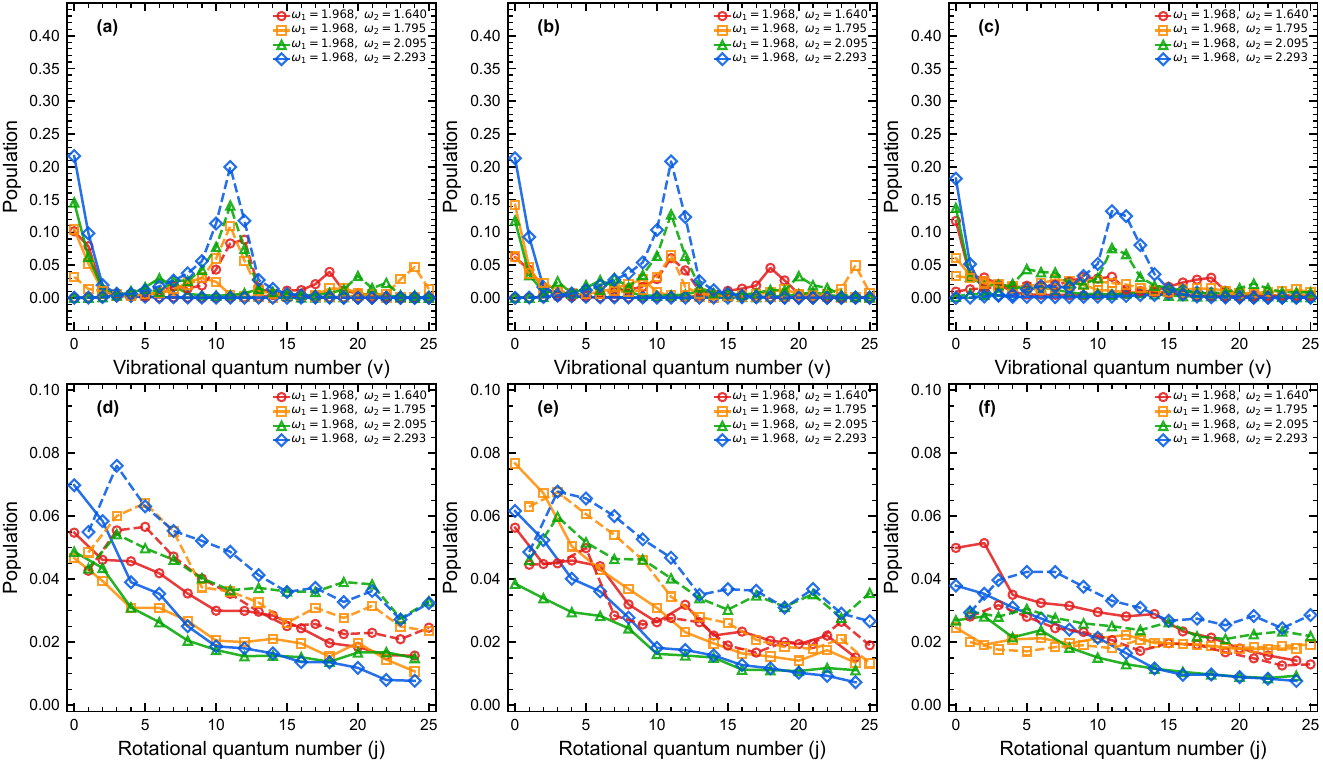}
\caption{The populations from the dynamics calculations in the double-mode continuous-wave field for the initial rovibrational state $(v_0,j_0)=(0,0)$. (a)--(c) Vibrational populations and (d)--(f) rotational populations for a fixed first mode ($\hbar\omega_1=1.968~\mathrm{eV}$, $I_1=3.0\times10^{10}~\mathrm{W/cm^2}$) and different second-mode photon energies ($\hbar\omega_2\neq1.968~\mathrm{eV}$) at $I_2=3.0\times10^{9}~\mathrm{W/cm^2}$ (a),(d); $I_2=3.0\times10^{10}~\mathrm{W/cm^2}$ (b),(e); and $I_2=3.0\times10^{11}~\mathrm{W/cm^2}$ (c),(f). All results are time-integrated fractions over $10$--$15~\mathrm{ps}$. Markers on solid and dashed lines denote the vibrational [(a)--(c)] or rotational [(d)--(f)] states of the \(X\) and \(A\) states, respectively.}
\label{fig:two-color-cw}
\end{figure}

To examine the difference between continuous-wave two-color fields and pulsed two-color fields, we analyze the time-integrated fraction over \(10\text{--}15~\mathrm{ps}\), as defined in Eq.~\eqref{eq:time_averaged_channel_fraction} and shown in Figure~\ref{fig:two-color-cw}. This analysis does not imply that the double-mode result is a weighted superposition of the two single-mode results, and the correspondence of the peak position with the single-mode case at \(\hbar\omega_1=1.968~\mathrm{eV}\) is reported here as an observation rather than as evidence of additivity. The vibrational distributions show that, at the lower second-mode intensity, the dominant $X\rightarrow A$ transfer peak remains near the vibrational level characteristic of the single-mode case with \(\hbar\omega_1=1.968~\mathrm{eV}\). In contrast, at the higher second-mode intensity, the vibrational distributions change qualitatively. For second-mode photon energies below \(1.968~\mathrm{eV}\), (i.e. \(\hbar\omega_2=1.640\) and \(1.795~\mathrm{eV}\)), the vibrational population peak associated with the dominant single-mode transfer channel is strongly suppressed. As the second photon energy exceeds \(1.968~\mathrm{eV}\) (i.e., \(\hbar\omega_2=2.095\) and \(2.293~\mathrm{eV}\)), the dominant vibrational peak persists, while the overall distribution becomes broader as shown in Figures~\ref{fig:two-color-cw}(a)--(c). Moreover, the contrasting vibrational population distributions obtained at second-mode photon energies of 1.640 and 2.293 eV are preserved upon angular-grid refinement, as shown in Figure~S5 of the SI.

Figure~\ref{fig:two-color-cw}(a) shows that, for \(I_2=3.0\times10^{9}~\mathrm{W/cm^2}\) and \(\hbar\omega_2=2.095~\mathrm{eV}\), a population appears near \(v=20\) on \(A\) state. In the corresponding single-mode result with $I_0=3.0\times10^{9}~\mathrm{W/cm^2}$ and $\hbar\omega_c=2.095~\mathrm{eV}$ in Figure~\ref{fig:one-color-cw}(a), this feature is barely visible. By comparison, it becomes more pronounced in the single-mode result at the higher intensity of $I_0=3.0\times10^{10}~\mathrm{W/cm^2}$ in Figure~\ref{fig:one-color-cw}(b). This comparison indicates that the population of this additional channel is sensitive to the field intensity and suggests that bichromatic driving can modify the associated $X$-$A$ population transfer.

Additional vibrational population peaks are also observed in the $X$ state in Figure~\ref{fig:two-color-cw}, particularly for $\hbar\omega_2=1.640$ and 1.795~eV. These features are consistent with two-photon-like population-transfer pathways involving the two laser frequencies. Moreover, an additional population peak appears near \(v=24\) in the \(A\) state for \(\hbar\omega_2=1.795\) eV in Figure~\ref{fig:two-color-cw}(b). As summarized in Table~\ref{tab:energy_matching}, the residual energy difference after subtracting one photon energy of the first mode, \(E_{A,v=24}-\hbar\omega_1-E_{X,v=0}\), is 0.1734 eV, which closely matches the frequency difference \(\hbar(\omega_1-\omega_2)=0.173\) eV. This energy matching is consistent with a possible three-step transition involving two absorptions from the first mode and one stimulated emission into the second mode, although the detailed dynamical pathway remains to be further elucidated.

The rotational distributions in Figures~\ref{fig:two-color-cw}(d)--(f) show that varying the second-mode photon energy mainly redistributes the rotational populations, with visible differences in the low-\(j\) components within the rotational quantum-number range considered \(0 \leq j \leq 25\). Furthermore, increasing the second-mode intensity generally reduces the low-$j$ populations within the displayed rotational range. As illustrated in Figure~S5, the high-intensity rotational populations exhibit quantitative sensitivity to the angular-grid resolution, particularly at $\hbar\omega_2=1.640$ eV. Nevertheless, the contrasting A-state vibrational distribution features at $\hbar\omega_2=1.640$ and 2.293 eV are retained upon angular-grid refinement.

In summary, this work employs the TDSE with a two-electronic-state model to investigate the LICI-mediated rovibrational dynamics of \ce{Na2} under single- and double-mode laser fields. The main findings are summarized as follows. \textbf{(I)} Within the scanned parameter ranges, enhanced population transfer is associated with both near-resonant coupling and the proximity of the corresponding vibrational levels to the LICI region. Near-resonantly coupled states located close to the LICI exhibit relatively large transition populations, whereas those located farther from the LICI show substantially weaker transfer. When effective near-resonant coupling is absent, the population transfer is also strongly suppressed. Increasing the intensity alters the total population and broadens its distribution. This broadening is consistent with the combined influence of Autler-Townes splitting, AC Stark shifts, intensity borrowing, and repeated \(X\)-\(A\) transitions. Increasing the field intensity also promotes population redistribution toward higher rotational states within the displayed range. \textbf{(II)} A weak second mode largely preserves the dominant $X\rightarrow A$ vibrational transfer channel characteristic of the first mode, whereas a strong second mode qualitatively modifies the vibrational distributions. When the second-mode photon energy is lower than that of the first mode, the dominant population peak associated with the efficient transfer channel is strongly suppressed. When the second-mode photon energy is higher, the dominant peak persists, but the overall vibrational distribution becomes broader. Additional vibrational population peaks in the $X$ and $A$ states are consistent with two-photon-like and three-step repeated $X$-$A$ transition pathways involving combinations of the two laser frequencies, although the detailed dynamical pathways remain to be established. Within the displayed rotational range, varying the second-mode photon energy mainly redistributes the rotational populations, particularly in the low-$j$ components, whereas increasing the second-mode intensity generally reduces the population in low-$j$ levels. \textbf{(III)} Within the parameter ranges considered, shorter Gaussian pulses produce broader vibrational population distributions under near-resonant conditions, consistent with their wider spectral bandwidth, while the \(X\to A\) population transfer is reduced associated with the shorter interaction time. In contrast, rotational excitation becomes more pronounced as the pulse duration increases. Under ultrashort-pulse conditions, rotational excitation is generally weak at most photon energies but becomes appreciable under near-resonant conditions.

\section*{Acknowledgments}

W.D.\ acknowledges financial support from the National Natural Science Foundation of China (Grant Nos.~22273075 and 22361142829) and the Zhejiang Provincial Natural Science Foundation (Grant No.~XHD24B0301). The authors acknowledge computational resources and technical support from Westlake University High-Performance Computing Center. F.A.\ thanks Dr.~Vahid Mosallanejad and Ruihao Bi for helpful discussions.

\clearpage

\bibliography{references}

@article{Halasz2011light,
  title     = {Light-Induced Conical Intersections: Topological Phase, Wave Packet Dynamics, and Molecular Alignment},
  author    = {Hal{\'a}sz, G{\'a}bor J. and {\v{S}}indelka, Milan and Moiseyev, Nimrod and Cederbaum, Lorenz S. and Vib{\'o}k, {\'A}gnes},
  journal   = {The Journal of Physical Chemistry A},
  year      = {2012},
  volume    = {116},
  number    = {11},
  pages     = {2636--2643},
  month     = nov,
  publisher = {American Chemical Society},
  issn      = {1520-5215},
  doi       = {10.1021/jp206860p},
  url       = {https://doi.org/10.1021/jp206860p}
}

@article{Moiseyev2011the,
  title     = {The Effect of Polarization on the Light-Induced Conical Intersection Phenomenon},
  author    = {Moiseyev, Nimrod and {\v{S}}indelka, Milan},
  journal   = {Journal of Physics B: Atomic, Molecular and Optical Physics},
  year      = {2011},
  volume    = {44},
  number    = {11},
  pages     = {111002},
  month     = may,
  publisher = {IOP Publishing},
  issn      = {1361-6455},
  doi       = {10.1088/0953-4075/44/11/111002},
  url       = {https://doi.org/10.1088/0953-4075/44/11/111002}
}

@article{Halasz2012light,
  title     = {Light-Induced Conical Intersections for Short and Long Laser Pulses: {Floquet} and Rotating Wave Approximations versus Numerical Exact Results},
  author    = {Hal{\'a}sz, G{\'a}bor J. and Vib{\'o}k, {\'A}gnes and Moiseyev, Nimrod and Cederbaum, Lorenz S.},
  journal   = {Journal of Physics B: Atomic, Molecular and Optical Physics},
  year      = {2012},
  volume    = {45},
  number    = {13},
  pages     = {135101},
  month     = may,
  publisher = {IOP Publishing},
  issn      = {1361-6455},
  doi       = {10.1088/0953-4075/45/13/135101},
  url       = {https://doi.org/10.1088/0953-4075/45/13/135101}
}

@article{Szidarovszky2018direct,
  title     = {Direct Signatures of Light-Induced Conical Intersections on the Field-Dressed Spectrum of {Na$_2$}},
  author    = {Szidarovszky, Tam{\'a}s and Hal{\'a}sz, G{\'a}bor J. and Cs{\'a}sz{\'a}r, Attila G. and Cederbaum, Lorenz S. and Vib{\'o}k, {\'A}gnes},
  journal   = {The Journal of Physical Chemistry Letters},
  year      = {2018},
  volume    = {9},
  number    = {11},
  pages     = {2739--2745},
  month     = may,
  publisher = {American Chemical Society},
  issn      = {1948-7185},
  doi       = {10.1021/acs.jpclett.8b01102},
  url       = {https://doi.org/10.1021/acs.jpclett.8b01102}
}

@article{Halasz2011conical,
  title     = {Conical Intersections Induced by Light: {Berry} Phase and Wavepacket Dynamics},
  author    = {Hal{\'a}sz, G{\'a}bor J. and Vib{\'o}k, {\'A}gnes and {\v{S}}indelka, Milan and Moiseyev, Nimrod and Cederbaum, Lorenz S.},
  journal   = {Journal of Physics B: Atomic, Molecular and Optical Physics},
  year      = {2011},
  volume    = {44},
  number    = {17},
  pages     = {175102},
  month     = aug,
  publisher = {IOP Publishing},
  issn      = {1361-6455},
  doi       = {10.1088/0953-4075/44/17/175102},
  url       = {https://doi.org/10.1088/0953-4075/44/17/175102}
}

@article{Sindelka2011strong,
  title     = {Strong Impact of Light-Induced Conical Intersections on the Spectrum of Diatomic Molecules},
  author    = {{\v{S}}indelka, Milan and Moiseyev, Nimrod and Cederbaum, Lorenz S.},
  journal   = {Journal of Physics B: Atomic, Molecular and Optical Physics},
  year      = {2011},
  volume    = {44},
  number    = {4},
  pages     = {045603},
  month     = feb,
  publisher = {IOP Publishing},
  issn      = {1361-6455},
  doi       = {10.1088/0953-4075/44/4/045603},
  url       = {https://doi.org/10.1088/0953-4075/44/4/045603}
}

@article{Halasz2012the,
  title     = {The Effect of Light-Induced Conical Intersections on the Alignment of Diatomic Molecules},
  author    = {Hal{\'a}sz, G{\'a}bor J. and Vib{\'o}k, {\'A}gnes and {\v{S}}indelka, Milan and Cederbaum, Lorenz S. and Moiseyev, Nimrod},
  journal   = {Chemical Physics},
  year      = {2012},
  volume    = {399},
  pages     = {146--150},
  month     = may,
  publisher = {Elsevier},
  issn      = {0301-0104},
  doi       = {10.1016/j.chemphys.2011.06.038},
  url       = {https://doi.org/10.1016/j.chemphys.2011.06.038}
}

@article{Kubel2020probing3,
  title     = {Probing Multiphoton Light-Induced Molecular Potentials},
  author    = {K{\"u}bel, M. and Spanner, M. and Dube, Z. and Naumov, A. Yu. and Chelkowski, S. and Bandrauk, A. D. and Vrakking, M. J. J. and Corkum, P. B. and Villeneuve, D. M. and Staudte, A.},
  journal   = {Nature Communications},
  year      = {2020},
  volume    = {11},
  number    = {1},
  pages     = {2596},
  month     = may,
  publisher = {Springer Nature},
  issn      = {2041-1723},
  doi       = {10.1038/s41467-020-16422-2},
  url       = {https://doi.org/10.1038/s41467-020-16422-2}
}

@article{Sun2023directly,
  title     = {Directly Revealing the Geometric Phase Effect of Dissociative {D$_2^+$} by Two-Color Strong-Field Photodissociation},
  author    = {Sun, Zhaopeng and Liu, Yunquan},
  journal   = {Physical Chemistry Chemical Physics},
  year      = {2023},
  volume    = {25},
  number    = {26},
  pages     = {17397--17402},
  publisher = {Royal Society of Chemistry},
  issn      = {1463-9084},
  doi       = {10.1039/D3CP00962A},
  url       = {https://doi.org/10.1039/D3CP00962A}
}

@article{Sun2024manipulating,
  title     = {Manipulating Quantum Interference in Two-Color {($\omega+3\omega$)} Strong Laser Field Photodissociation Dynamics of {D$_2^+$}},
  author    = {Sun, Zhaopeng and Liu, Yunquan},
  journal   = {The Journal of Physical Chemistry A},
  year      = {2024},
  volume    = {128},
  number    = {25},
  pages     = {5021--5027},
  month     = jun,
  publisher = {American Chemical Society},
  issn      = {1520-5215},
  doi       = {10.1021/acs.jpca.4c03176},
  url       = {https://doi.org/10.1021/acs.jpca.4c03176}
}

@article{Barriga2024floquet,
  title     = {{Floquet} Engineering of a Diatomic Molecule through a Bichromatic Radiation Field},
  author    = {Barriga, Edgar and Foa Torres, Luis E. F. and C{\'a}rdenas, Carlos},
  journal   = {Journal of Chemical Theory and Computation},
  year      = {2024},
  volume    = {20},
  number    = {6},
  pages     = {2559--2569},
  month     = mar,
  publisher = {American Chemical Society},
  issn      = {1549-9626},
  doi       = {10.1021/acs.jctc.3c01277},
  url       = {https://doi.org/10.1021/acs.jctc.3c01277}
}

@article{Zemke1981investigation,
  title     = {An Investigation of Radiative Transition Probabilities for the {$A,{}^1\Sigma^+ - X,{}^1\Sigma^+$} Bands of {Na$_2$}},
  author    = {Zemke, W. T. and Verma, K. K. and Vu, T. and Stwalley, W. C.},
  journal   = {Journal of Molecular Spectroscopy},
  year      = {1981},
  volume    = {85},
  number    = {1},
  pages     = {150--176},
  month     = jan,
  publisher = {Elsevier},
  issn      = {0022-2852},
  doi       = {10.1016/0022-2852(81)90316-7},
  url       = {https://doi.org/10.1016/0022-2852(81)90316-7}
}

@article{Magnier1993potential,
  title     = {Potential Curves for the Ground and Excited States of the {Na$_2$} Molecule up to the ({$3s+5p$}) Dissociation Limit: Results of Two Different Effective Potential Calculations},
  author    = {Magnier, S. and Milli{\'e}, Ph. and Dulieu, O. and Masnou-Seeuws, F.},
  journal   = {The Journal of Chemical Physics},
  year      = {1993},
  volume    = {98},
  number    = {9},
  pages     = {7113--7125},
  month     = may,
  publisher = {AIP Publishing},
  issn      = {1089-7690},
  doi       = {10.1063/1.464755},
  url       = {https://doi.org/10.1063/1.464755}
}

@article{Lill1982discrete,
  title     = {Discrete variable representations and sudden models in quantum scattering theory},
  author    = {Lill, J.V. and Parker, G.A. and Light, J.C.},
  journal   = {Chemical Physics Letters},
  year      = {1982},
  volume    = {89},
  number    = {6},
  pages     = {483--489},
  month     = jul,
  publisher = {Elsevier BV},
  issn      = {0009-2614},
  doi       = {10.1016/0009-2614(82)83051-0},
  url       = {https://doi.org/10.1016/0009-2614(82)83051-0}
}

@article{Light1985generalized,
  title     = {Generalized Discrete Variable Approximation in Quantum Mechanics},
  author    = {Light, J. C. and Hamilton, I. P. and Lill, J. V.},
  journal   = {The Journal of Chemical Physics},
  year      = {1985},
  volume    = {82},
  number    = {3},
  pages     = {1400--1409},
  month     = feb,
  publisher = {AIP Publishing},
  issn      = {1089-7690},
  doi       = {10.1063/1.448462},
  url       = {https://doi.org/10.1063/1.448462}
}

@article{Colbert1992a,
  title     = {A Novel Discrete Variable Representation for Quantum Mechanical Reactive Scattering via the {$S$}-Matrix {Kohn} Method},
  author    = {Colbert, Daniel T. and Miller, William H.},
  journal   = {The Journal of Chemical Physics},
  year      = {1992},
  volume    = {96},
  number    = {3},
  pages     = {1982--1991},
  month     = feb,
  publisher = {AIP Publishing},
  issn      = {1089-7690},
  doi       = {10.1063/1.462100},
  url       = {https://doi.org/10.1063/1.462100}
}

@incollection{Light2000discrete,
  title     = {Discrete-Variable Representations and Their Utilization},
  author    = {Light, John C. and Carrington, Tucker, Jr.},
  booktitle = {Advances in Chemical Physics},
  year      = {2000},
  volume    = {114},
  pages     = {263--310},
  publisher = {John Wiley \& Sons},
  doi       = {10.1002/9780470141731.ch4},
  url       = {https://doi.org/10.1002/9780470141731.ch4}
}

@article{Kosloff1983a,
  title   = {A Fourier Method Solution for the Time-Dependent Schr{\"o}dinger Equation as a Tool in Molecular Dynamics},
  author  = {Kosloff, D. and Kosloff, R.},
  journal = {Journal of Computational Physics},
  year    = {1983},
  volume  = {52},
  number  = {1},
  pages   = {35--53},
  month   = oct,
  doi     = {10.1016/0021-9991(83)90015-3},
  url     = {https://doi.org/10.1016/0021-9991(83)90015-3}
}

@article{Kosloff1988time,
  title     = {Time-dependent quantum-mechanical methods for molecular dynamics},
  author    = {Kosloff, Ronnie},
  journal   = {The Journal of Physical Chemistry},
  year      = {1988},
  volume    = {92},
  number    = {8},
  pages     = {2087--2100},
  month     = apr,
  publisher = {American Chemical Society (ACS)},
  issn      = {1541-5740},
  doi       = {10.1021/j100319a003},
  url       = {https://doi.org/10.1021/j100319a003}
}

@article{1991Nonadiabatic,
  title={Nonadiabatic molecular dynamics},
  author={ Tully, John C. },
  journal={International Journal of Quantum Chemistry},
  volume={40},
  number={Supplement S25},
  pages={299-309},
  year={1991},
}

@article{2012Nonadiabatic,
  title={Nonadiabatic Quantum Chemistry—Past, Present, and Future},
  author={ Yarkony, David R. },
  journal={Chemical Reviews},
  volume={112},
  number={1},
  pages={481-498},
  year={2012},
}

@article{annurev-physchem-032210-103522,
   author = "Domcke, Wolfgang and Yarkony, David R.",
   title = "Role of Conical Intersections in Molecular Spectroscopy and Photoinduced Chemical Dynamics", 
   journal= "Annual Review of Physical Chemistry",
   year = "2012",
   volume = "63",
   number = "Volume 63, 2012",
   pages = "325-352",
   doi = "10.1146/annurev-physchem-032210-103522",
   url = "https://www.annualreviews.org/content/journals/10.1146/annurev-physchem-032210-103522",
   publisher = "Annual Reviews",
   issn = "1545-1593",
   type = "Journal Article",
  }

@article{doi:10.1073/pnas.0407997101,
author = {Tadeusz Andruni{\'{o}}w  and Nicolas Ferr{\'{e}}  and Massimo Olivucci },
title = {Structure, initial excited-state relaxation, and energy storage of rhodopsin resolved at the multiconfigurational perturbation theory level},
journal = {Proceedings of the National Academy of Sciences},
volume = {101},
number = {52},
pages = {17908-17913},
year = {2004},
doi = {10.1073/pnas.0407997101},
URL = {https://www.pnas.org/doi/abs/10.1073/pnas.0407997101},
eprint = {https://www.pnas.org/doi/pdf/10.1073/pnas.0407997101},
}

@article{2020Intermolecular,
  title={Intermolecular conical intersections in molecular aggregates},
  author={ Sio, Antonietta De  and  Sommer, Ephraim  and  Nguyen, Xuan Trung  and  Gro, Lynn  and  Lienau, Christoph },
  journal={Nature Nanotechnology},
  pages={1-6},
  year={2020},
}

@article{2010Conical,
  title={Conical intersection dynamics of the primary photoisomerization event in vision},
  author={ Polli, Dario  and  Altoe, Piero  and  Weingart, Oliver  and  Spillane, Katelyn M.  and  Manzoni, Cristian  and  Brida, Daniele  and  Tomasello, Gaia  and  Orlandi, Giorgio  and  Kukura, Philipp  and  Mathies, Richard A. },
  journal={Nature},
  volume={467},
  number={7314},
  pages={440-443},
  year={2010},
}

@article{Moiseyev_2008,
doi = {10.1088/0953-4075/41/22/221001},
url = {https://doi.org/10.1088/0953-4075/41/22/221001},
year = {2008},
month = {nov},
publisher = {},
volume = {41},
number = {22},
pages = {221001},
author = {Moiseyev, Nimrod and {\v{S}}indelka, Milan and Cederbaum, Lorenz S},
title = {Laser-induced conical intersections in molecular optical lattices},
journal = {Journal of Physics B: Atomic, Molecular and Optical Physics},
}

@article{PhysRevLett.116.143004,
  title = {Observation of Quantum Interferences via Light-Induced Conical Intersections in Diatomic Molecules},
  author = {Natan, Adi and Ware, Matthew R. and Prabhudesai, Vaibhav S. and Lev, Uri and Bruner, Barry D. and Heber, Oded and Bucksbaum, Philip H.},
  journal = {Phys. Rev. Lett.},
  volume = {116},
  issue = {14},
  pages = {143004},
  numpages = {5},
  year = {2016},
  month = {Apr},
  publisher = {American Physical Society},
  doi = {10.1103/PhysRevLett.116.143004},
  url = {https://link.aps.org/doi/10.1103/PhysRevLett.116.143004}
}

@article{PhysRevLett.122.063603,
  title = {Revealing the Presence of Potential Crossings in Diatomics Induced by Quantum Cavity Radiation},
  author = {Triana, Johan F. and Sanz-Vicario, Jos\'e Luis},
  journal = {Phys. Rev. Lett.},
  volume = {122},
  issue = {6},
  pages = {063603},
  numpages = {5},
  year = {2019},
  month = {Feb},
  publisher = {American Physical Society},
  doi = {10.1103/PhysRevLett.122.063603},
  url = {https://link.aps.org/doi/10.1103/PhysRevLett.122.063603}
}

@article{doi:10.1021/acs.jpclett.0c01574,
author = {F{\'{a}}bri, Csaba and Lasorne, Benjamin and Hal{\'{a}}sz, G{\'{a}}bor J. and Cederbaum, Lorenz S. and Vib{\'{o}}k, Agnes},
title = {Striking Generic Impact of Light-Induced Non-Adiabaticity in Polyatomic Molecules},
journal = {The Journal of Physical Chemistry Letters},
volume = {11},
number = {13},
pages = {5324-5329},
year = {2020},
doi = {10.1021/acs.jpclett.0c01574},
    note ={PMID: 32530631}

}

@article{doi:10.1021/acs.accounts.6b00295,
author = {Ebbesen, Thomas W.},
title = {Hybrid Light–Matter States in a Molecular and Material Science Perspective},
journal = {Accounts of Chemical Research},
volume = {49},
number = {11},
pages = {2403-2412},
year = {2016},
}

@Article{D0SC05164K,
author ={F{\'{a}}bri, Csaba and Hal{\'{a}}sz, G{\'{a}}bor J. and Cederbaum, Lorenz S. and Vib{\'{o}}k, Agnes},
title  ="Born-Oppenheimer approximation in optical cavities: from success to breakdown",
journal  ="Chem. Sci.",
year  ="2021",
volume  ="12",
issue  ="4",
pages  ="1251-1258",
publisher  ="The Royal Society of Chemistry",
doi  ="10.1039/D0SC05164K",
url  ="http://dx.doi.org/10.1039/D0SC05164K",
}

@book{Cederbaum1997,
  editor = {L. S. Cederbaum and K. C. Kulander and N. H. March},
  title = {Atoms and Molecules in Intense Fields},
  series = {Structure and Bonding},
  volume = {86},
  publisher = {Springer},
  year = {1997},
  doi = {10.1007/BFb0110540}
}

@article{PhysRevA.45.4998,
  title = {Calculation of photoemission from atoms subject to intense laser fields},
  author = {Krause, Jeffrey L. and Schafer, Kenneth J. and Kulander, Kenneth C.},
  journal = {Phys. Rev. A},
  volume = {45},
  issue = {7},
  pages = {4998--5010},
  numpages = {0},
  year = {1992},
  month = {Apr},
  publisher = {American Physical Society},
  doi = {10.1103/PhysRevA.45.4998},
  url = {https://link.aps.org/doi/10.1103/PhysRevA.45.4998}
}

@inbook{doi:https://doi.org/10.1002/9780470142813.ch2,
author = {K{\"{o}}ppel, H. and Domcke, W. and Cederbaum, L. S.},
publisher = {John Wiley \& Sons, Ltd},
isbn = {9780470142813},
title = {Multimode Molecular Dynamics Beyond the Born-Oppenheimer Approximation},
booktitle = {Advances in Chemical Physics},
chapter = {},
pages = {59-246},
doi = {10.1002/9780470142813.ch2},
url = {https://onlinelibrary.wiley.com/doi/abs/10.1002/9780470142813.ch2},
eprint = {https://onlinelibrary.wiley.com/doi/pdf/10.1002/9780470142813.ch2},
year = {1984}
}

@article{annurev:/content/journals/10.1146/annurev.physchem.55.091602.094335,
   author = "Worth, Graham A. and Cederbaum, Lorenz S.",
   title = "BEYOND BORN-OPPENHEIMER: Molecular Dynamics Through a Conical Intersection", 
   journal= "Annual Review of Physical Chemistry",
   year = "2004",
   volume = "55",
   number = "Volume 55, 2004",
   pages = "127-158",
   doi = "10.1146/annurev.physchem.55.091602.094335",
   url = "https://www.annualreviews.org/content/journals/10.1146/annurev.physchem.55.091602.094335",
   publisher = "Annual Reviews",
   issn = "1545-1593",
   type = "Journal Article",
  }

@article{PhysRevLett.85.4876,
  title = {Dissociation Dynamics of ${H}_{2}^{+}$ in Intense Laser Fields: Investigation of Photofragments from Single Vibrational Levels},
  author = {S\"andig, K. and Figger, H. and H\"ansch, T. W.},
  journal = {Phys. Rev. Lett.},
  volume = {85},
  issue = {23},
  pages = {4876--4879},
  numpages = {0},
  year = {2000},
  month = {Dec},
  publisher = {American Physical Society},
  doi = {10.1103/PhysRevLett.85.4876},
  url = {https://link.aps.org/doi/10.1103/PhysRevLett.85.4876}
}

@article{PhysRevA.68.053401,
  title = {Quantitative theory-versus-experiment comparison for the intense laser dissociation of ${\mathrm{H}}_{2}^{+}$},
  author = {Serov, V. N. and Keller, A. and Atabek, O. and Billy, N.},
  journal = {Phys. Rev. A},
  volume = {68},
  issue = {5},
  pages = {053401},
  numpages = {16},
  year = {2003},
  month = {Nov},
  publisher = {American Physical Society},
  doi = {10.1103/PhysRevA.68.053401},
  url = {https://link.aps.org/doi/10.1103/PhysRevA.68.053401}
}

@article{PhysRevA.77.033416,
  title = {Role of nuclear rotation in dissociation of $\mathrm{H}_{2}{}^{+}$ in a short laser pulse},
  author = {Anis, Fatima and Esry, B. D.},
  journal = {Phys. Rev. A},
  volume = {77},
  issue = {3},
  pages = {033416},
  numpages = {11},
  year = {2008},
  month = {Mar},
  publisher = {American Physical Society},
  doi = {10.1103/PhysRevA.77.033416},
  url = {https://link.aps.org/doi/10.1103/PhysRevA.77.033416}
}

@article{PhysRevA.84.033422,
  title = {Fragmentation due to centrifugal forces in the photodissociation of ${{\mathrm{H}}_{2}}^{+}$ in intense laser fields},
  author = {Fischer, Michael and Lorenz, Ulf and Schmidt, Burkhard and Schmidt, R\"udiger},
  journal = {Phys. Rev. A},
  volume = {84},
  issue = {3},
  pages = {033422},
  numpages = {5},
  year = {2011},
  month = {Sep},
  publisher = {American Physical Society},
  doi = {10.1103/PhysRevA.84.033422},
  url = {https://link.aps.org/doi/10.1103/PhysRevA.84.033422}
}

@article{PhysRevA.88.043413,
  title = {Nuclear-wave-packet quantum interference in the intense laser dissociation of the D${}_{2}$${}^{+}$ molecule},
  author = {Hal\'asz, G\'abor J. and Vib\'ok, \'Agnes and Moiseyev, Nimrod and Cederbaum, Lorenz S.},
  journal = {Phys. Rev. A},
  volume = {88},
  issue = {4},
  pages = {043413},
  numpages = {6},
  year = {2013},
  month = {Oct},
  publisher = {American Physical Society},
  doi = {10.1103/PhysRevA.88.043413},
  url = {https://link.aps.org/doi/10.1103/PhysRevA.88.043413}
}

@article{10.1021/acs.jpclett.4c02312,
    author = {Avanessian, Chris and Wang, Yuchen and Yarkony, David R.},
    title = {Floquet-Engineered Photodissociation Simulated Using
Coupled Potential Energy and Dipole Matrices},
    journal = {The Journal of Physical Chemistry Letters},
    volume = {15},
    number = {39},
    pages = {9905-9911},
    year = {2024},
    month = {09},
    issn = {1948-7185},
    doi = {10.1021/acs.jpclett.4c02312},
    url = {https://doi.org/10.1021/acs.jpclett.4c02312},
    eprint = {https://pubs.acs.org/jpclcd/article-pdf/15/39/9905/3359170/jz4c02312.pdf},
}

@article{10.1021/acs.accounts.8b00571,
    author = {Xie, Changjian and Malbon, Christopher L. and Guo, Hua and Yarkony, David R.},
    title = {Up to a Sign. The Insidious Effects of Energetically
Inaccessible Conical Intersections on Unimolecular Reactions},
    journal = {Accounts of Chemical Research},
    volume = {52},
    number = {2},
    pages = {501-509},
    year = {2019},
    month = {02},
    issn = {0001-4842},
    doi = {10.1021/acs.accounts.8b00571},
    url = {https://doi.org/10.1021/acs.accounts.8b00571},
    eprint = {https://pubs.acs.org/achre4/article-pdf/52/2/501/12235672/ar8b00571.pdf},
}

@article{10.1021/acs.jpclett.0c01278,
    author = {An, Feng and Chen, Junjie and Hu, Xixi and Guo, Hua and Xie, Daiqian},
    title = {Nonadiabatic Electronic Energy Transfer in the Chemical
Oxygen–Iodine Laser: Powered by Derivative Coupling or Spin–Orbit
Coupling?},
    journal = {The Journal of Physical Chemistry Letters},
    volume = {11},
    number = {12},
    pages = {4768-4773},
    year = {2020},
    month = {05},
    issn = {1948-7185},
    doi = {10.1021/acs.jpclett.0c01278},
    url = {https://doi.org/10.1021/acs.jpclett.0c01278},
    eprint = {https://pubs.acs.org/jpclcd/article-pdf/11/12/4768/13401302/jz0c01278.pdf},
}

@book{Tannor2007Introduction,
  title     = {Introduction to Quantum Mechanics: A Time-Dependent Perspective},
  author    = {Tannor, David J.},
  year      = {2007},
  publisher = {University Science Books},
  address   = {Sausalito, CA},
  isbn      = {9781891389238},
  pages     = {662}
}

@incollection{Weinacht2019FieldFree,
  title     = {Field-Free Dynamics},
  author    = {Weinacht, Thomas C. and Pearson, Brett J.},
  booktitle = {Time-Resolved Spectroscopy: An Experimental Perspective},
  publisher = {CRC Press, Taylor \& Francis Group},
  address   = {Boca Raton, FL},
  year      = {2019},
  chapter   = {5},
  pages     = {75--92}
}

@article{10.1021/jp504889e,
    author = {Hal{\'{a}}sz, G{\'{a}}bor
J. and Csehi, Andr{\'{a}}s and Vib{\'{o}}k, {\'{A}}gnes and Cederbaum, Lorenz S.},
    title = {Influence
of Light-Induced Conical Intersection on
the Photodissociation Dynamics of D2+ Starting
from Individual Vibrational Levels},
    journal = {The Journal of Physical Chemistry A},
    volume = {118},
    number = {51},
    pages = {11908-11915},
    year = {2014},
    month = {12},
    issn = {1089-5639},
    doi = {10.1021/jp504889e},
    url = {https://doi.org/10.1021/jp504889e},
    eprint = {https://pubs.acs.org/jpcafh/article-pdf/118/51/11908/14690232/jp504889e.pdf},
}

@article{10.1021/acs.jpclett.6c02764,
    author = {Han, Jiayue and An, Feng and Dou, Wenjie},
    title = {Nonadiabatic
Dynamics near Multiple Light-Induced
Conical Intersections under Bichromatic Driving: Quantum Wave-Packet
Dynamics versus Floquet Surface Hopping},
    journal = {The Journal of Physical Chemistry Letters},
    volume = {17},
    number = {41},
    pages = {11885-11895},
    year = {2026},
    month = {10},
    issn = {1948-7185},
    doi = {10.1021/acs.jpclett.6c02764},
    url = {https://doi.org/10.1021/acs.jpclett.6c02764},
    eprint = {https://pubs.acs.org/jpclcd/article-pdf/17/41/11885/68739346/acs.jpclett.6c02764.pdf},
}

@article{PhysRevA.100.033414,
  title = {Rovibronic spectra of molecules dressed by light fields},
  author = {Szidarovszky, Tam{\'a}s and Cs{\'a}sz{\'a}r, Attila G. and Hal{\'a}sz, G{\'a}bor J. and Vib{\'o}k, {\'A}gnes},
  journal = {Phys. Rev. A},
  volume = {100},
  issue = {3},
  pages = {033414},
  numpages = {12},
  year = {2019},
  month = {Sep},
  publisher = {American Physical Society},
  doi = {10.1103/PhysRevA.100.033414},
  url = {https://link.aps.org/doi/10.1103/PhysRevA.100.033414}
}

@article{VERMA1981131,
title = {New observations and analyses of the laser excited fluorescence of the {$A\,{}^1\Sigma_u^+$--$X\,{}^1\Sigma_g^+$} bands of the {Na$_2$} molecule},
journal = {Journal of Molecular Spectroscopy},
volume = {85},
number = {1},
pages = {131-149},
year = {1981},
issn = {0022-2852},
doi = {10.1016/0022-2852(81)90315-5},
url = {https://www.sciencedirect.com/science/article/pii/0022285281903155},
author = {K.K. Verma and T.H. Vu and W.C. Stwalley}
}

@article{10.1119/5.0123126,
    author = {Kashem, Md Shakil Bin and Davies, Morgan and Pant, Lok and Bayram, S. Burcin},
    title = {Molecular spectroscopy as a laboratory experiment: Measurement of important parameters of sodium diatomic molecules},
    journal = {American Journal of Physics},
    volume = {91},
    number = {12},
    pages = {1015-1022},
    year = {2023},
    month = {12},
    issn = {0002-9505},
    doi = {10.1119/5.0123126},
    url = {https://doi.org/10.1119/5.0123126},
    eprint = {https://pubs.aip.org/aapt/ajp/article-pdf/91/12/1015/20107044/1015_1_5.0123126.pdf},
}

@article{Trotter1959,
  title = {On the product of semi-groups of operators},
  author = {Trotter, H. F.},
  journal = {Proc. Am. Math. Soc.},
  volume = {10},
  pages = {545--551},
  year = {1959}
}

@article{Suzuki1993,
  title = {General theory of fractal path integrals with applications to many-body theories and statistical physics},
  author = {Suzuki, M.},
  journal = {Proc. Jpn. Acad. Ser. B},
  volume = {69},
  pages = {161--166},
  year = {1993}
}

@article{Poulin2011,
  title = {Quantum simulation of time-dependent Hamiltonians and the convenient illusion of space},
  author = {Poulin, D. and Qarry, A. and Somma, R. and Verstraete, F.},
  journal = {Phys. Rev. Lett.},
  volume = {106},
  pages = {170501},
  year = {2011}
}

\clearpage

\begin{table}[htbp]
\centering
\caption{Laser parameters for double-mode continuous-wave fields. Each value of $\hbar\omega_2$ is combined with all three intensities $I_2$.}
\label{tab:laser_parameters}
\setlength{\tabcolsep}{5pt}
\renewcommand{\arraystretch}{1.15}
\begin{tabular}{cccc}
\hline
$\hbar\omega_1$ (eV) &
$\hbar\omega_2$ (eV) &
$I_1$ ($\mathrm{W/cm^2}$) &
$I_2$ ($\mathrm{W/cm^2}$) 
\\
\hline
1.968  & 1.640 & $3.0\times10^{10}$ & $3.0\times10^{9}$, $3.0\times10^{10}$, $3.0\times10^{11}$
\\
1.968  & 1.795 & $3.0\times10^{10}$ & $3.0\times10^{9}$, $3.0\times10^{10}$, $3.0\times10^{11}$
\\
1.968  & 2.095 & $3.0\times10^{10}$ & $3.0\times10^{9}$, $3.0\times10^{10}$, $3.0\times10^{11}$
\\
1.968  & 2.293 & $3.0\times10^{10}$ & $3.0\times10^{9}$, $3.0\times10^{10}$, $3.0\times10^{11}$
\\
\hline
\end{tabular}
\end{table}

\clearpage
\begin{table}[htbp]
\centering
\caption{Comparison of vibrational energy differences and 
    photon-energy differences for the tentatively assigned 
    two-photon-like and three-step transitions in bichromatic 
    laser fields.}
\label{tab:energy_matching}
\setlength{\tabcolsep}{5pt}
\renewcommand{\arraystretch}{1.15}
\begin{tabular}{cccc}
\hline
Transition &
$\Delta E$ (eV) &
$\Delta E_{\mathrm{ph}}$ (eV) &
$|\delta|$ (meV)
\\
\hline
$|X,v=0\rangle\xrightarrow{}|X,v=9\rangle$  & 0.169 & 0.173 & 4.0
\\
$|X,v=0\rangle\xrightarrow{}|X,v=18\rangle$  & 0.323 & 0.328 & 5.0
\\
$|X,v=0\rangle\xrightarrow{}|A,v=24\rangle$  & 0.1734 & 0.173 & 0.4
\\

\hline
\end{tabular}
    \vspace{2mm}
    \parbox{0.6\linewidth}{\footnotesize
    For the \(X\)-state transitions, 
    $\Delta E=E_{X,v}-E_{X,0}$.
    For the \(A\)-state transition, 
    $\Delta E=E_{A,v}-\hbar\omega_1-E_{X,0}$.
    The photon-energy difference is defined as 
    $\Delta E_{\mathrm{ph}}=\hbar(\omega_1-\omega_2)$,
    and the energy mismatch is given by 
    $|\delta|=|\Delta E-\Delta E_{\mathrm{ph}}|$.}
\end{table}

\clearpage

\clearpage

\clearpage

\clearpage

\clearpage

\clearpage

\clearpage

\end{document}


\newpage

\section*{S1. Numerical Convergence and Grid-Sensitivity Tests}

To assess the numerical stability of the calculated rovibrational population distributions, additional convergence and grid-sensitivity tests are performed with respect to the spatial DVR grids and the propagation time step under representative continuous-wave field conditions. Unless otherwise specified, the initial rovibrational state is $(v_0,j_0)=(0,0)$. The time-averaged populations are evaluated over the interval of 10--15 ps using the normalization procedure defined in Eq.~(13) of the main text. All comparisons focus on the vibrational and rotational population distributions of the A electronic state. The radial and angular coordinate ranges are kept fixed at $R\in[1,12]$ bohr and $\theta\in[0,\pi]$, respectively.

\subsection*{S1.1. Convergence with Respect to the Spatial DVR Grids}

We first examine the convergence with respect to the radial and angular DVR grids under a single-mode continuous-wave field with a photon energy of $\hbar\omega_c=1.968$ eV and an intensity of $I_0=3.0\times10^{10}$ W/cm$^2$. The results obtained using the original grid of 150 radial and
55 angular DVR points are compared with those obtained using 180 radial and 71 angular DVR points. The propagation time step is fixed at $\Delta t=1$ a.u. in both calculations. The time-averaged vibrational and rotational population distributions within $0\leq v\leq25$ and $0\leq j\leq25$, respectively, are compared to assess the stability of the rovibrational distributions discussed in the main text. The reference conditions correspond to the results at $\hbar\omega_c=1.968$ eV in Figures~4(b) and 4(e) of the main text.

\begin{figure}[H]
\centering
\includegraphics[width=0.48\linewidth]{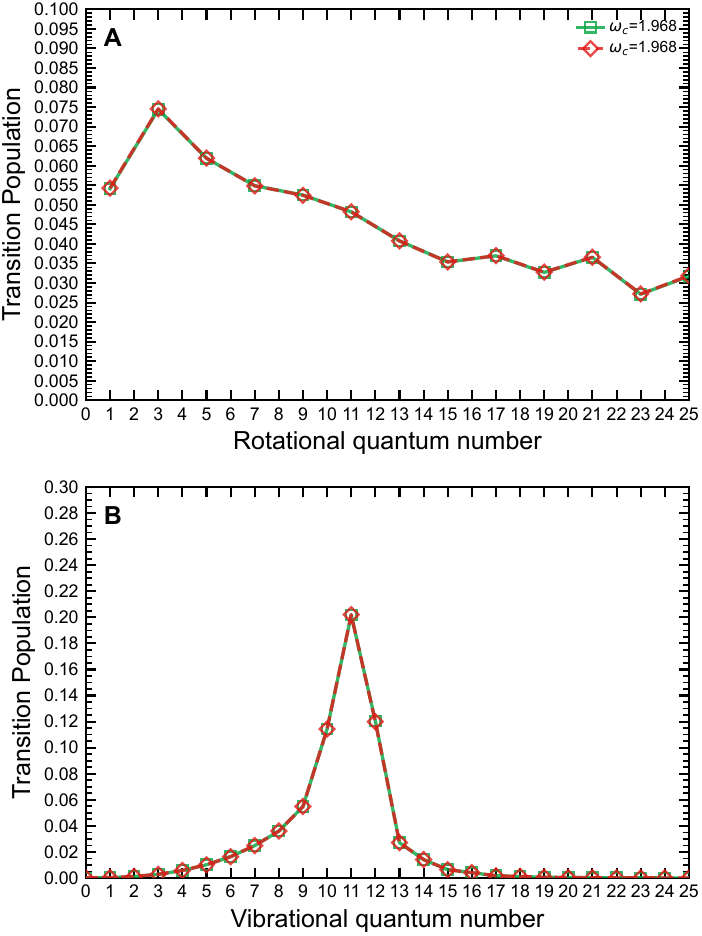}
\caption{Time-averaged rotational (panel A) and vibrational (panel B) population distributions within $0\leq j\leq25$ and $0\leq v\leq25$ in a single-mode continuous-wave field with a photon energy of $\hbar\omega_c=1.968$~eV and an intensity of $I_0=3.0\times10^{10}$~W/cm$^2$. Green solid lines: 150 radial and 55 angular DVR points. Red dashed lines: 180 radial and 71 angular DVR points. The propagation time step is fixed at $\Delta t=1$ a.u. in both calculations.}
\label{fig:si-spatial-grid}
\end{figure}

\subsection*{S1.2. Convergence with Respect to the Propagation Time Step}

The convergence with respect to the propagation time step is examined under the same single-mode continuous-wave field conditions, $\hbar\omega_c=1.968$ eV and $I_0=3.0\times10^{10}$ W/cm$^2$. The calculations are performed using time steps of $\Delta t=1.0$ and $0.5$ a.u., while the radial and angular
DVR grids are kept fixed at 150 and 55 points, respectively. The time-averaged rovibrational population distributions within the displayed quantum-number ranges are compared. This comparison is used to assess the sensitivity of the resulting rovibrational distributions to the temporal discretization.

\begin{figure}[H]
\centering
\includegraphics[width=0.48\linewidth]{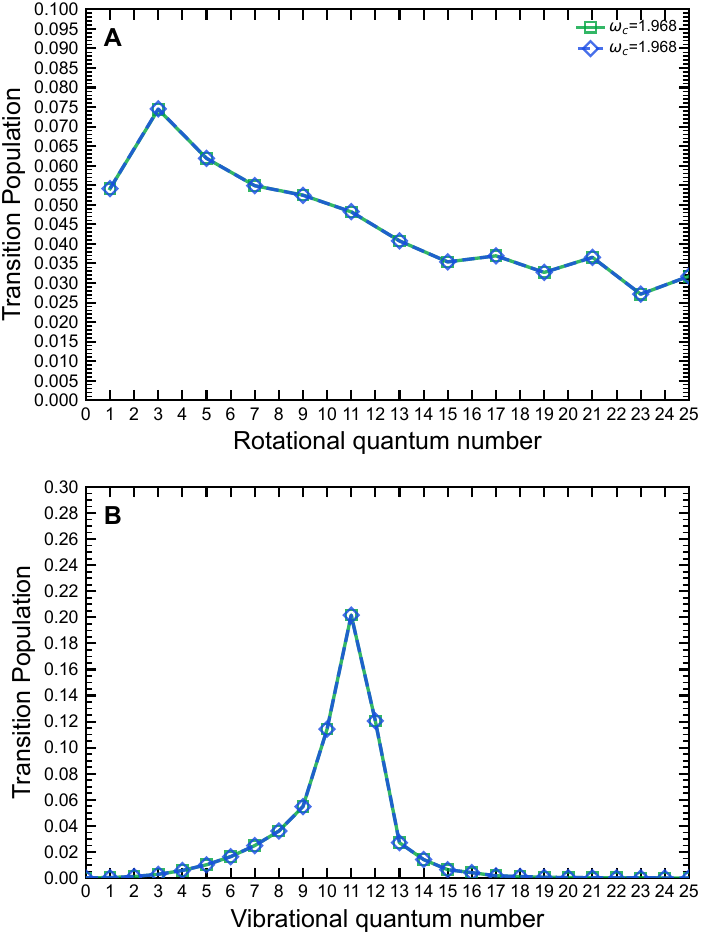}
\caption{Time-averaged rotational (panel A) and vibrational (panel B) population distributions within $0\leq j\leq25$ and $0\leq v\leq25$ in a single-mode continuous-wave field with a photon energy of $\hbar\omega_c=1.968$~eV and an intensity of $I_0=3.0\times10^{10}$~W/cm$^2$. Green solid lines: $\Delta t=1.0$ a.u. Blue dashed lines: $\Delta t=0.5$ a.u. The radial and angular DVR grids are fixed at 150 and 55 points, respectively, in both calculations.}
\label{fig:si-time-step}
\end{figure}

\subsection*{S1.3. Radial- and Angular-Grid Sensitivity under High-Intensity Single- and Double-Mode Fields}

To examine the sensitivity of the calculated rovibrational dynamics to the spatial grid resolution under high-intensity conditions, additional calculations are performed by varying both the radial and angular DVR grids. Specifically, calculations using 150 and 180 radial DVR points and 55 and 71 Gauss-Legendre angular DVR points are compared. The propagation time step is fixed at \(\Delta t=1\)~a.u.

\begin{figure}[H]
\centering
\includegraphics[width=0.48\linewidth]{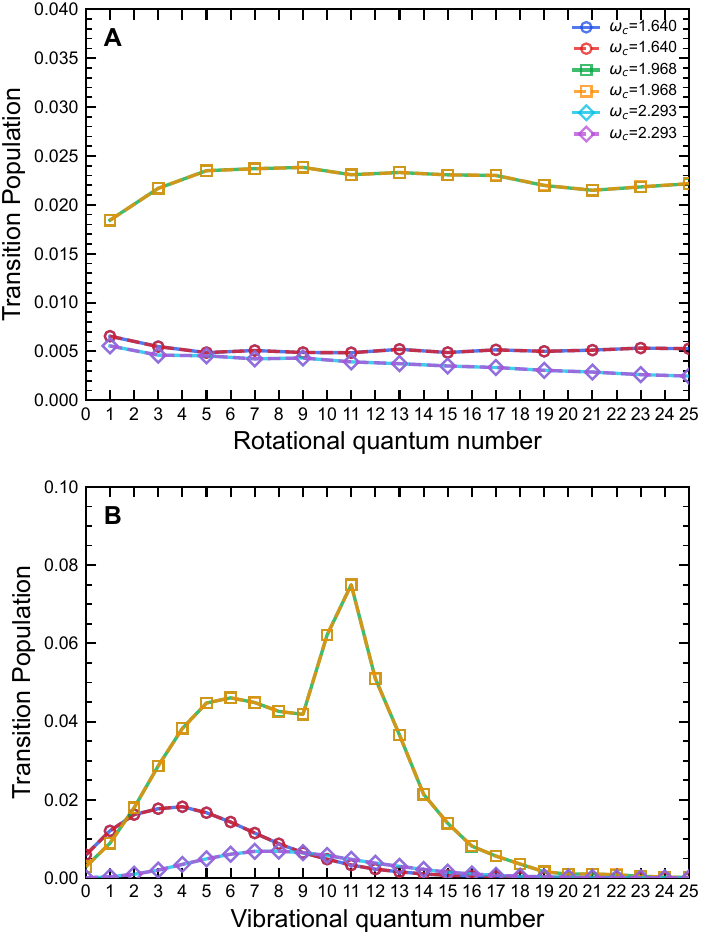}
\caption{Time-averaged rotational (panel A) and vibrational (panel B) population distributions within $0\leq j\leq25$ and $0\leq v\leq25$ in a single-mode continuous-wave field with photon energies of \(\hbar\omega_c=1.640,\ 1.968,\) and \(2.293\)~eV and an intensity of $I_0=3.0\times10^{11}$~W/cm$^2$. The solid lines: 150 radial and 55 angular DVR points. The dashed lines: 180 radial and 55 angular DVR points. The propagation time step is fixed at $\Delta t=1$ a.u. in both calculations.}
\label{fig:si-one-color-radial-grid}
\end{figure}

\begin{figure}[H]
\centering
\includegraphics[width=0.48\linewidth]{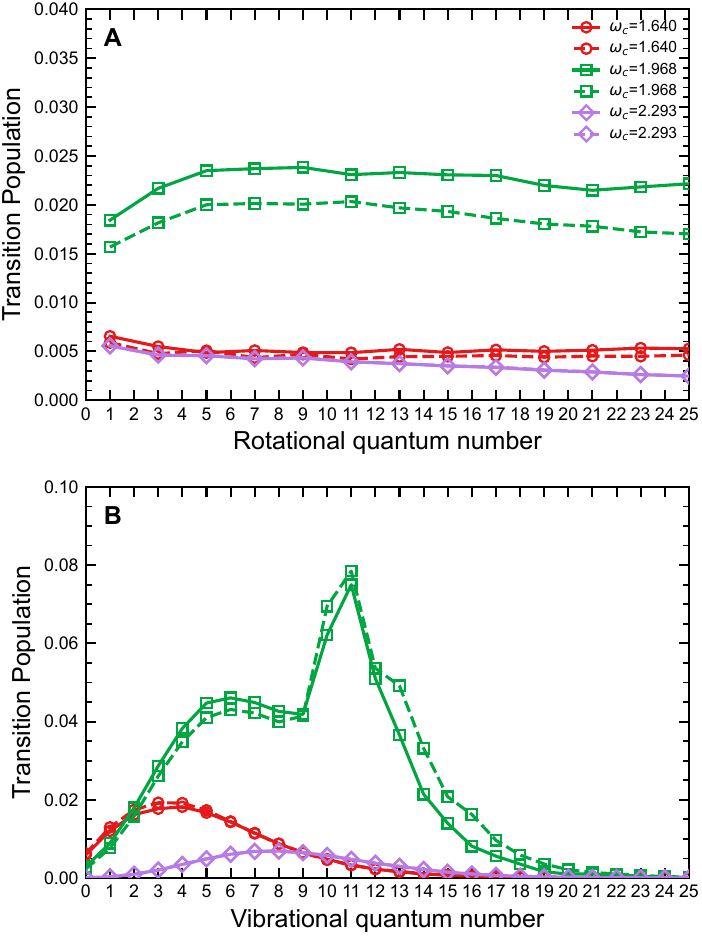}
\caption{Time-averaged rotational (panel A) and vibrational (panel B) population distributions within $0\leq j\leq25$ and $0\leq v\leq25$ in a single-mode continuous-wave field with photon energies of  \(\hbar\omega_c=1.640,\ 1.968,\) and \(2.293\)~eV and an intensity of $I_0=3.0\times10^{11}$~W/cm$^2$. The solid lines: 150 radial and 55 angular DVR points. The dashed lines: 150 radial and 71 angular DVR points. The propagation time step is fixed at $\Delta t=1$ a.u. in both calculations.}
\label{fig:si-one-color-angular-grid}
\end{figure}

For the single-mode continuous-wave field, the calculations are performed at photon energies of \(\hbar\omega_c=1.640,\ 1.968,\) and \(2.293\)~eV, with an intensity of \(I_0=3.0\times10^{11}\)~W/cm$^2$. The effects of radial- and angular-grid refinement are examined separately in Figures~\ref{fig:si-one-color-radial-grid} and~\ref{fig:si-one-color-angular-grid}, respectively, by comparing the time-averaged vibrational and rotational population distributions within the displayed quantum-number ranges. These calculations correspond to the representative high-intensity single-mode results in Figures~4(c) and 4(f) of the main text.

The angular-grid sensitivity is also examined under bichromatic continuous-wave fields. The first-mode parameters are fixed at $\hbar\omega_1=1.968$ eV and $I_1=3.0\times10^{10}$ W/cm$^2$, while the second-mode intensity is set to $I_2=3.0\times10^{11}$ W/cm$^2$. Representative second-mode photon energies $\hbar\omega_2=1.640$ and $2.293$~eV are selected to examine the angular-grid sensitivity of the population redistribution under different bichromatic excitation conditions. The results obtained using 55 and 71 angular DVR points are compared for the time-averaged vibrational and rotational distributions within $0\leq v\leq25$ and $0\leq j\leq25$. These calculations correspond to the representative high-intensity double-mode results in Figures~7(c) and 7(f) of the main text.

\begin{figure}[H]
\centering
\includegraphics[width=0.48\linewidth]{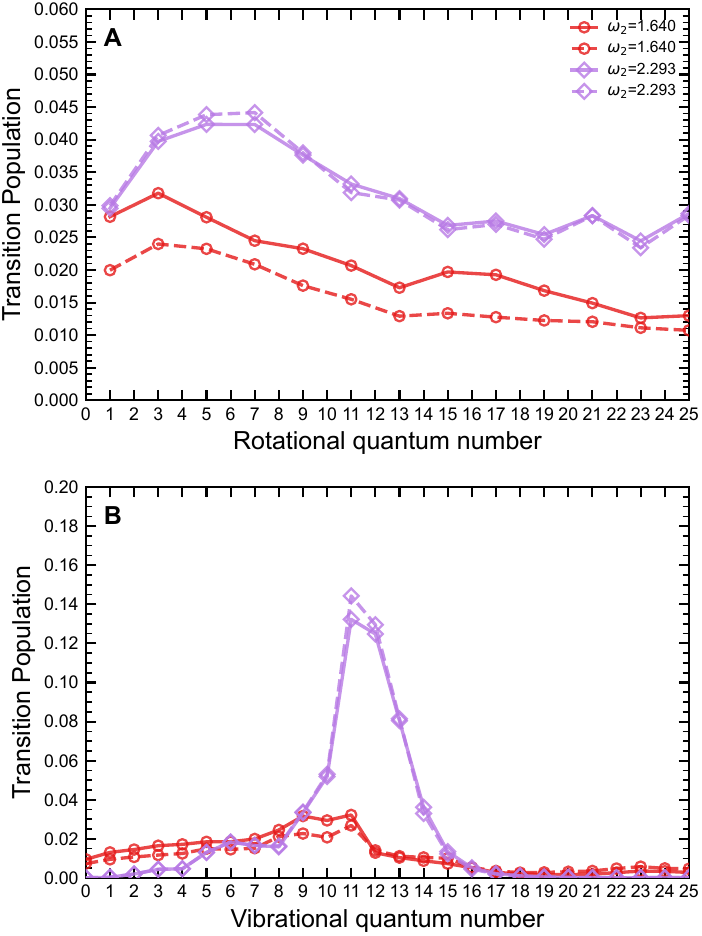}
\caption{Time-averaged rotational (panel A) and vibrational (panel B) population distributions within $0\leq j\leq25$ and $0\leq v\leq25$ in a double-mode continuous-wave field with second-mode photon energies of $\hbar\omega_2=1.640$ and 2.293~eV and an intensity of $I_2=3.0\times10^{11}$~W/cm$^2$. The first-mode parameters are fixed at $\hbar\omega_1=1.968$ eV and $I_1=3.0\times10^{10}$ W/cm$^2$. The solid lines: 150 radial and 55 angular DVR points. The dashed lines: 150 radial and 71 angular DVR points. The propagation time step is fixed at $\Delta t=1$ a.u. in both calculations.}
\label{fig:si-two-color-angular-grid}
\end{figure}

Figures~\ref{fig:si-spatial-grid} and~\ref{fig:si-time-step} show that spatial-grid refinement and a reduction in the propagation time step produce negligible changes in the population distributions under the reference conditions. Figure~\ref{fig:si-one-color-radial-grid} further shows that the high-intensity single-mode distributions are insensitive to the radial-grid refinement examined. Under high-intensity conditions, the calculated populations retain quantitative sensitivity to the angular-grid resolution, particularly in the rotational distributions (Figures~\ref{fig:si-one-color-angular-grid} and~\ref{fig:si-two-color-angular-grid}). Nevertheless, the principal vibrational distribution features, including the suppression of the $A$-state population peak near $v=11$ at $\hbar\omega_2=1.640$ eV and its persistence at $\hbar\omega_2=2.293$ eV, are observed at both angular-grid resolutions. Accordingly, the high-intensity results in the main text are interpreted primarily in terms of qualitative population redistribution.
